\documentclass{article}

\usepackage[affil-it]{authblk}
\usepackage[usenames,dvipsnames]{xcolor}
\usepackage{amsfonts}
\usepackage{amsmath,amsthm,amssymb,dsfont}
\usepackage{enumerate}
\usepackage{graphicx}	
\usepackage{subcaption}
\usepackage[margin=3cm]{geometry}
\usepackage{url}
\usepackage{todonotes}
\usepackage{bbm}

\usepackage{tikz}

\usepackage{pifont}
\usepackage{multirow}
\usepackage{makecell}

\usepackage{epsfig}
\usetikzlibrary{shapes.symbols,patterns} 
\usetikzlibrary{decorations.pathreplacing,angles,quotes}
\usepackage{pgfplots}
\pgfplotsset{compat=1.10}
\usepgfplotslibrary{fillbetween}

\definecolor{linkblue}{HTML}{001487}
\usepackage{hyperref}
\hypersetup{colorlinks=true,citecolor=linkblue,linkcolor=linkblue,filecolor=linkblue,urlcolor=linkblue,breaklinks=true}

\usepackage{nicefrac}
\usepackage{mathtools}
\usepackage[nameinlink,capitalize,noabbrev]{cleveref}

\usepackage{algorithm}
\usepackage{algorithmic}

\usepackage{mdframed}
\usepackage{aligned-overset}

\theoremstyle{plain}
\newtheorem{theorem}{Theorem}[section]
\newtheorem{lemma}[theorem]{Lemma}

\newtheorem{corollary}[theorem]{Corollary}
\newtheorem{proposition}[theorem]{Proposition}

\theoremstyle{definition}
\newtheorem{definition}[theorem]{Definition}
\newtheorem{remark}[theorem]{Remark}
\newtheorem{example}[theorem]{Example}

\usepackage{tcolorbox}
\tcbuselibrary{skins,breakable}
\tcolorboxenvironment{definition}{}
\tcolorboxenvironment{theorem}{colback=pink!25!white,colframe=pink!100!black,breakable, pad at break*=2mm}
\tcolorboxenvironment{lemma}{colback=yellow!5!white,colframe=yellow!75!black,breakable, pad at break*=2mm}
\tcolorboxenvironment{corollary}{colback=Dandelion!5!white,colframe=Dandelion!75!black,breakable, pad at break*=2mm}
\tcolorboxenvironment{proposition}{colback=Emerald!5!white,colframe=Emerald!75!black,breakable, pad at break*=2mm}
\tcolorboxenvironment{claim}{colback=RoyalBlue!5!white,colframe=RoyalBlue!75!black,breakable, pad at break*=2mm}
\tcolorboxenvironment{conjecture}{colback=red!5!white,colframe=red!75!black,breakable, pad at break*=2mm}
\tcolorboxenvironment{example}{colback=white,colframe=lightgray,breakable, pad at break*=2mm}
\tcolorboxenvironment{remark}{colback=white,colframe=lightgray,breakable, pad at break*=2mm}
\tcolorboxenvironment{question}{colback=lightgray!5!white,colframe=lightgray!75!black,breakable, pad at break*=2mm}
\tcolorboxenvironment{fact}{colback=Purple!5!white,colframe=Purple!75!black,breakable, pad at break*=2mm}

\DeclareRobustCommand{\abbrevcrefs}{%
\Crefname{theorem}{Thm.}{Thms.}%
\Crefname{corollary}{Cor.}{Cors.}%
\Crefname{lemma}{Lem.}{Lems.}%
\Crefname{proposition}{Prop.}{Props.}%
\Crefname{equation}{Eq.}{Eqs.}%
\Crefname{example}{Ex.}{Exs.}%
}

\DeclareRobustCommand{\Cshref}[1]{{\abbrevcrefs\Cref{#1}}}

\newcommand*{\PP}{\mathbb{P}}
\newcommand*{\E}{\mathbb{E}}
\newcommand*{\ee}{\mathrm{e}}

\newcommand*{\cC}{\mathcal{C}}

\newcommand*{\cH}{\mathcal{H}}

\newcommand*{\cR}{\mathcal{R}}

\newcommand*{\N}{\mathbb{N}}

\newcommand*{\LOCC}{\mathrm{LOCC}}

\newcommand*{\St}{\mathrm{S}}

\newcommand*{\eps}{\varepsilon}

\newcommand*{\rank}{\mathrm{rank}}

\newcommand*{\id}{\mathds{1}}
\newcommand*{\poly}{\mathrm{poly}}

\newcommand*{\supp}{\mathrm{supp}}
\newcommand*{\tr}{\mathrm{tr}}
\newcommand*{\ket}[1]{| #1 \rangle}
\newcommand*{\bra}[1]{\langle #1 |}

\newcommand{\proj}[1]{|#1\rangle\!\langle #1|}

\newcommand{\TV}{\mathrm{TV}}

\DeclareMathOperator{\SYM}{SYM}

\newcommand*{\ci}{\mathrm{i}} 
\newcommand*{\di}{\mathrm{d}} 

\newcommand{\norm}[1]{\left\lVert#1\right\rVert}

\usepackage{float}

 \allowdisplaybreaks

\title{Replica entanglement equals entanglement cost}

 \author{\normalsize Giulia Mazzola$^{1}$, Renato Renner$^{1}$, and David Sutter$^{2}$}
  \affil{\small $^{1}$Institute for Theoretical Physics, ETH Zurich\\
  $^{2}$IBM Research, Zurich
 }
  \date{}

\begin{document}

\maketitle

\begin{abstract}
We show that the entanglement cost of a bipartite state $\rho_{AB}$ equals its replica entanglement, defined as the asymptotic minimum of $\frac{1}{n}H(A^n)$ over all joint states whose single-copy marginals equal $\rho_{AB}$. Our proof relies on a new superadditivity property of entanglement cost. At its core lies a channel that asymptotically decouples tensor power states from a reference system while increasing entanglement by at most a sublinear amount. We discuss a lower bound on the entropy of Hawking radiation obtained by the gravitational replica trick.
\end{abstract}

\section{Introduction}

 Many statements in quantum information theory refer to several copies of a quantum state. When the preparation of a state $\rho$ is repeated $n$ times, we usually describe the resulting systems by the tensor power $\rho^{\otimes n}$. This description makes two distinct assumptions: (i) each system, taken on its own, is in state $\rho$, and (ii) the systems are independent. 

For a measurement $\{M_x\}_x$ on a single system, assumption~(i) alone determines the probability $p(x)=\tr[M_x\rho]$ of obtaining outcome $x$. Independence~(ii) enters when a joint measurement on several systems is used to infer a nonlinear property of $\rho$. For example, the purity is an expectation value on two independent copies, $\tr[\rho^2]=\tr[F(\rho\otimes\rho)]$, where $F$ is the swap operator.\footnote{Recall the swap trick: for any two operators $X$ and $Y$ on the same Hilbert space, $\tr[XY] = \tr[F(X \otimes Y)]$.} More generally, any polynomial of degree $k$ in $\rho$ can be written as an expectation value on $k$ independent copies. In particular, $\tr[\rho^k]=\tr[\tau_k\,\rho^{\otimes k}]$, where $\tau_k$ cyclically permutes the $k$ copies.\footnote{Note that assumption~(ii) enters even if the $k$ systems are measured separately and only their outcomes are combined, as in randomized measurements or classical shadows~\cite{brydges19,HKP_classical-shadows}. The resulting estimate still depends on the joint state of the $k$ systems through the correlations between their outcomes.} The von Neumann entropy $H(\rho)=-\tr[\rho\log\rho]$ is not a polynomial in $\rho$, so no fixed number of copies yields such a representation. It does, however, have an operational interpretation in the limit of many independent copies. By Schumacher compression~\cite{Schumacher95}, $H(\rho)$ is the optimal number of qubits per copy needed to store $\rho^{\otimes n}$ as $n\to\infty$.

Assumptions~(i) and~(ii) are idealizations about the source and, in general, cannot be certified. Recent work has therefore considered several notions of an approximate iid structure~\cite{MSR_almost_iid,GPL26,MR_operational}. A common feature is that small groups of systems are, on average over the choice of systems, approximately described by a tensor power~\cite{GPL26}. In particular, these notions retain assumption~(i) approximately, in the sense that the average single-system marginal is close to $\rho$.

\paragraph{Copies without independence.} Here we go to the extreme with respect to assumption~(ii) and drop it altogether, while keeping assumption~(i) in its ideal form. Imagine that a source distributes one system to each of $n$ agents, who never interact, and each agent is promised a system in state $\rho$. This promise fixes every single-system marginal to be exactly $\rho$, but leaves the correlations between the systems arbitrary.\footnote{If this constraint is imposed only approximately and on average over the systems, the resulting set contains all notions of approximate iid structure mentioned above, and in this sense can be regarded as the weakest notion of a copy.} Another scenario is a device that outputs one system in state $\rho$ per use but keeps an internal memory between uses, so that its outputs are correlated. Formally, for any density matrix $\rho_A \in \St(A)$ on a Hilbert space $A$, where $\St(A)$ denotes the set of density matrices on $A$, we call a density matrix $\sigma_{A^n} \in \St(A^{n})$ an \emph{$n$-replica state} of $\rho_A$ whenever every single-copy marginal equals $\rho_A$. The set of all such states is given by
\begin{align}
\label{eq_replica_set}
\cR^n(\rho) \,:=\, \big\{ \sigma_{A^n} \in\St(A^{n})\ :\  \sigma_{A_i} =\rho_{A} \ \forall\, i =1,\ldots,n \big\}\,,
\end{align}
where $\sigma_{A_i} \coloneqq \tr_{A^n \setminus A_i}[\sigma_{A^n}]$ denotes the $i$-th marginal. 
Clearly, the tensor power state is an $n$-replica state, i.e.~$\rho^{\otimes n} \in \cR^n(\rho)$. In general, however, replica states may exhibit strong correlations between the systems. 

These correlations further distinguish replica states from approximate iid states. Information measures cannot be expected to take similar values on replica states as on tensor power states \smash{$\rho^{\otimes n}$}. Even local tomography, which for approximate iid states asymptotically yields the same estimates as for tensor power (iid) states~\cite[Theorem~10]{ND26}, can tell the two apart. An illustrative example is the GHZ state \smash{$\ket{\Psi}_{A^n} = \frac{1}{\sqrt{2}} (\ket{0}^{\otimes n} + \ket{1}^{\otimes n})$}, which is an $n$-replica state of the maximally mixed qubit state $\tau_A = \frac12\id_A$. Its entropy is \smash{$H(\proj{\Psi}_{A^n})=0$}, whereas \smash{$H(\tau_A^{\otimes n}) = n$}. Moreover, measuring all qubits of $\ket{\Psi}_{A^n}$ in the $Z$-basis yields $n$ identical outcomes, so that the fraction of outcomes equal to $1$ is either $0$ or $1$, each with probability $\frac12$, whereas for $\tau_A^{\otimes n}$ it is close to $\frac12$ with high probability.

\paragraph{Replica entanglement.} We may nevertheless study how much a quantity can change when tensor power states are relaxed to replica states. Abstractly, for $n\in \N$ and a function $f$ of interest, we may consider
\begin{align}
 I_n(\rho_A) \,:=\, \inf_{\sigma_{A^n} \in \cR^{n}(\rho)}  \frac{1}{n} f(\sigma_{A^n}) \,,
\end{align}
where the infimum ranges over all $n$-replica states of $\rho_A$. The tensor power $\rho_A^{\otimes n}$ is always feasible, but correlated replicas may achieve a smaller value. For example, if $f(\sigma_{A^n}) = H(A^n)_{\sigma}$ is the entropy of the full state, then $I_n(\rho_A) = 0$ for all $n\geq 2$. Indeed, for $\rho_A = \sum_i \lambda_i \proj{i}$, the pure state $\ket{\Psi}_{A^n}= \sum_i \sqrt{\lambda_i}\, \ket{i}^{\otimes n}$ is an $n$-replica state of $\rho_A$, generalizing the GHZ state from above.

\medskip
\noindent In this work we consider bipartite density matrices $\rho_{AB}\in \St(A \otimes B)$ and their replicas $\sigma_{A^nB^n}\in\cR^n(\rho)$. In this setting it becomes interesting to choose $f$ as the entropy of Alice's systems only.
\begin{definition}[Replica entanglement] \label{def_I_star}
Let $\rho_{AB}\in \St(A \otimes B)$. For $n\in\N$, we define
\begin{align}  \label{eq_I_n}
I_n^*(A\|B)_\rho \,:=\, \frac{1}{n} \min_{\sigma_{A^nB^n}\in\cR^n(\rho)} H(A^n)_\sigma \, ,
\end{align}
where $\cR^n(\rho)$ denotes the set of $n$-replica states defined in~\cref{eq_replica_set}. The limit $n \to \infty$ yields
\begin{align} \label{eq_I_infty}
I_\infty^*(A:B)_\rho \,:=\, \lim_{n\to\infty}I_n^*(A\|B)_\rho \,=\, \inf_{n\in\N}I_n^*(A\|B)_\rho \, ,
\end{align}
which we call \emph{replica entanglement}.\footnotemark 
\end{definition}
\footnotetext{We refer to~\cref{sec_RE} for a justification that this limit exists.}
\noindent To gain intuition for this quantity, consider the following two examples. If $\rho_{AB}= \proj{\psi}_{AB}$ is pure, then every replica $A_iB_i$ of an $n$-replica state is in a pure state and can therefore not be correlated with any other replica. Thus, the only $n$-replica state is the tensor power $\sigma_{A^nB^n}= \proj{\psi}^{\otimes n}_{AB}$, implying that $I_n^*(A\|B)_\psi = \frac1n H(A^n)_{\psi^{\otimes n}} = H(A)_{\psi}$ equals the entanglement entropy for all $n\in \N$. If, on the other hand, $\rho_{AB}$ is separable, it can be written as $\rho_{AB}=\sum_x p_x \proj{\phi_x}_A\otimes\proj{\chi_x}_B$ for a probability distribution $\{p_x\}_x$ and pure states $\ket{\phi_x}_A$ and $\ket{\chi_x}_B$, which need not be orthogonal. Then $\sigma_{A^nB^n}= \sum_x p_x (\proj{\phi_x}_A\otimes\proj{\chi_x}_B)^{\otimes n}$ is an $n$-replica state of $\rho_{AB}$ satisfying $H(A^n)_\sigma \leq H(p)$ independently of $n$, where $H(p)$ denotes the Shannon entropy of $\{p_x\}_x$, and hence $I_\infty^*(A:B)_\rho  = 0$. Intuitively, in the first example Alice's entropy is entirely due to the entanglement with Bob, which leaves no room for correlations with other replicas that could reduce her entropy. In the second example, her entropy is due to the classical randomness of the mixture. In the tensor power $\rho_{AB}^{\otimes n}$, the label $x$ is drawn independently for each replica, whereas in $\sigma_{A^nB^n}$ it is drawn only once and is the same for all replicas. Its entropy is therefore counted once instead of $n$ times, and the entropy per replica vanishes for $n\to\infty$. Hence, these two examples suggest that $I_\infty^*(A:B)_\rho$ quantifies the entanglement of $\rho_{AB}$.

Its mathematical properties are discussed in~\cref{sec_RE}. In particular, we show that replica entanglement $I_\infty^*(A:B)_\rho$ is symmetric under the exchange of $A$ and $B$, which is in general not the case for $I_n^*(A\|B)_\rho$ at finite $n$.

\paragraph{Related work.}
The set of replicas $\cR^n(\rho)$ was introduced in~\cite{BCFJS96,PHH08,PCMH09} under the name of broadcast copies. In~\cite{PCMH09} a replica quantity was studied, where the mutual information instead of the local entropy is minimized. It was observed in~\cite{PCMH09} that the resulting quantity is an entanglement measure. 
We refer to~\cref{rmk_broadcast_quantity} for a detailed discussion on how this quantity is related to the replica entanglement.
The reflected entropy introduced in~\cite{DF21} is closely related to $I^*_2(A\|B)_{\rho}$, where instead of optimizing over all replicas we consider the canonical purification. Despite its applications in holography~\cite{DF21}, from an information-theoretic perspective, the reflected entropy lacks the operationally relevant monotonicity property~\cite{lemm23}.\footnote{The monotonicity property ensures that the quantity cannot increase when ignoring a subsystem.}

\paragraph{Replicas in quantum gravity.} When studying entanglement in quantum many-body systems or quantum field theories, it is usually difficult to determine the density operator $\rho$ of interest explicitly~\cite{ECP10}. Its moments, however, are often more accessible. As described above, $\tr[\rho^k]=\tr[\tau_k\,\rho^{\otimes k}]$ is the expectation value of the cyclic shift operator $\tau_k$. For integer $k$, this expectation value can be computed as a path integral over $k$ independent copies of the system, which are glued together cyclically along the subsystem of interest. The von Neumann entropy is then obtained by an analytic continuation in $k$ via $H(\rho)=-\partial_k \log\tr[\rho^k]\big|_{k=1}$, a procedure known as the \emph{replica trick}~\cite{HLW94,calabrese-cardy-2004}.\footnote{In the context of~\cite{HLW94,calabrese-cardy-2004}, the $k$ copies are themselves called replicas. However, we reserve this term for the more general notion defined above.} In this setting, independence holds by construction. The Hamiltonian and the background geometry are fixed, and the copies do not interact. Hence, before the insertion of the cyclic shift operator, the path integral factorizes, yielding the joint state $\rho^{\otimes k}$. Such factorization is no longer guaranteed in more general settings, notably in quantum gravity, as we explain below.

\medskip
\noindent
\emph{The black hole information puzzle.} A particularly interesting application is the evaporation of black holes. Employing quantum field theory in curved spacetime, Hawking found the radiation of a black hole to be of thermal character, depending only on a few macroscopic parameters such as its mass, charge, and angular momentum~\cite{Hawking75,Hawking76}. Any further information about the matter that formed the black hole would thus seem to be lost. 
Stated in terms of the entropy $H(R)$ of the radiation system $R$, i.e., the joint entropy of all radiation quanta collected up to a given time, Hawking's prediction leads to a continuously increasing entropy during the evaporation. For a black hole that forms from a pure state, this stands in apparent contradiction to the unitarity of time evolution in quantum theory (at the latest when the black hole has evaporated completely), giving rise to the black hole information puzzle.
Modeling the evaporation as a random unitary process, Page calculated how the entropy $H(R)$ would change during the process, a result known as the \emph{Page curve}.\footnote{The use of such a model is supported by the idea that a black hole thermalizes information very quickly~\cite{HorowitzHubeny2000,Hayden-Preskill-2007,sekino-susskind_2008}.} He found that it should decrease again after a characteristic time, called the Page time, indicating that information could eventually escape the black hole~\cite{page1993average,Page1993,Hayden-Preskill-2007}. 
More recently, the Page curve was reproduced in semiclassical models of gravity involving quantum matter~\cite{Almheirietal2019,Penington2019,Almheirietal2020}, and subsequently derived with the replica trick~\cite{Almheiri2020,PSSY22}, seemingly contradicting Hawking’s view. In these derivations, a gravitational path integral involving $k$ copies of the black hole is used to ostensibly evaluate $\tr[\rho_R^k]$, and the result is continued to $k\to 1$ to obtain the desired entropy.

\medskip
\noindent
\emph{Correlated copies.} The gravitational path integral differs from that of quantum many-body systems and standard quantum field theories in a crucial respect. In gravity, the spacetime geometry is itself dynamical, and consequently there is no fixed background on which the copies are defined. The geometry can thus only be prescribed far away from each black hole, where gravity is negligible, and we will refer to this prescription as boundary conditions. The path integral then sums over all geometries that are compatible with these boundary conditions. In the replica calculations mentioned above, this sum includes geometries that connect different copies, known as \emph{replica wormholes}~\cite{Almheiri2020,PSSY22}. As a result, the path integral need no longer factorize across the copies, and the copies may thus be in a correlated state instead of the intended tensor power. Independence of the copies, i.e., assumption~(ii), is then no longer guaranteed, and identifying the result of the replica trick with the von Neumann entropy of the radiation of a single black hole is a priori not justified. 
An operational interpretation of these calculations was proposed in~\cite{MM21,RW21}. In this interpretation, the different copies describe identically prepared black holes whose radiation systems may be correlated. In particular, it was argued in~\cite{RW21} that, under suitable assumptions, the gravitational replica trick instead yields the regularized entropy $\lim_{n\to\infty}\frac1n H(R_1\cdots R_n)$ of the radiation of $n$ identically prepared black holes, while the radiation of each single black hole  may still be described by Hawking's state, whose entropy keeps growing. The path-integral calculations and Hawking's original calculation then concern different quantities and need not contradict each other.

A similar phenomenon occurs for many-body systems with random couplings, such as spin glasses~\cite{EA75,SK75,MPV87}. For a fixed realization of these couplings, the copies are independent. Since the same realization is shared by all copies, averaging over the couplings can nevertheless introduce correlations between them. Interestingly, sums over geometries have been related to such averages~\cite{Coleman88,GS88,SSS19,MM20}.\footnote{This connection is particularly explicit in Jackiw--Teitelboim gravity, a two-dimensional model of gravity, where the gravitational path integral with several asymptotic boundaries admits a description in terms of ensemble averages of products of partition functions of a common random Hamiltonian~\cite{SSS19}.}

\medskip
\noindent
\emph{Relation to this work.} To make the relation to our setting precise, consider $n$ identically prepared black holes that remain far apart at all times, and fix a time $t$ during their evaporation. For the $i$-th black hole, let $R_i$ be the radiation emitted up to time $t$ and $B_i$ the remaining black hole, which we regard as a quantum system, as is commonly assumed~\cite{Almheiri2020review}. In the gravitational path integral, identical preparation means that the same boundary conditions are imposed at a large distance from each black hole~\cite{MM21,RW21}. The geometry closer to each black hole is not prescribed, but it is summed over. The relation to our setting then consists of two points.

First, let $\rho_{RB}$ denote the joint state of a single black hole and its radiation at time $t$ for the given boundary conditions, and let $\sigma_{R^nB^n}$ denote the joint state of the $n$ black holes and their radiation.
If the non-signalling condition for gravitational path integrals~\cite[Eq.~(3.2)]{RW21} holds for each pair $R_iB_i$, preparing additional distant black holes leaves $\rho_{RB}$ unchanged.\footnote{Note that the required tensor product structure is nontrivial in gravity~\cite{MM21,Maxfield22}. The non-signalling property is often imposed as an assumption and may hold only approximately~\cite{RW21}. While~\cite{RW21} discusses this property for the radiation systems, we extend it here to the black holes together with their radiation. A weaker version of the resulting marginal constraint, requiring only that the average single-copy marginal be close to $\rho_{RB}$, is also retained by the notions of approximate iid structure mentioned above.} Thus $\sigma_{R_iB_i}=\rho_{RB}$ for all $i$. Consequently, $\sigma_{R^nB^n}$ is an $n$-replica state of $\rho_{RB}$. The boundary conditions do not, however, specify how the copies are related. In particular, geometries connecting different copies may give rise to correlations between them~\cite{MM21,RW21}.

Second, both settings involve a minimization of the radiation entropy. In gravity, the joint state $\sigma_{R^nB^n}$ is determined by the dynamics. More precisely, in the path integral, each geometry contributes with a weight determined by its action. The competing geometries are thus contributions to a single joint state $\sigma_{R^nB^n}$. In the semiclassical approximation, different geometries give rise to different candidate values for the entropy of the radiation, and to leading order, the smallest of these is selected~\cite{Almheiri2020,PSSY22,Almheiri2020review}.
In contrast,~\cref{def_I_star} refers to no dynamics and minimizes the entropy over all $n$-replica states. The resulting quantity is therefore a lower bound on the entropy per radiation system of any $n$-replica state of $\rho_{RB}$, and thus of $\sigma_{R^nB^n}$, provided that the first point applies.
Explicitly, by~\cref{def_I_star} and the subadditivity of the entropy,
\begin{align}
I_\infty^*(R:B)_\rho \,\leq\, \frac{1}{n} H(R^n)_\sigma \,\leq\, H(R)_\rho \, .
\end{align}
Under the assumptions of~\cite{RW21}, the quantity in the middle converges to the entropy obtained by the gravitational replica trick. Replica entanglement thus provides a lower bound on the latter. 

As the examples following \cref{def_I_star} illustrate, the extent to which the entropy can be reduced below $H(R)_\rho$ depends on the structure of $\rho_{RB}$. If $\rho_{RB}$ is pure, as for a known unitary evolution of a pure initial state, the $n$ pairs are necessarily independent, and the entropy per radiation system equals $H(R)_\rho$. Correlations among the radiation systems, and hence a reduction of the entropy per system, require $\rho_{RB}$ to be mixed, for instance because the dynamics depends on parameters that are unknown and shared by all copies~\cite{MM21,RW21}.\footnote{Interestingly, in the model of~\cite[Section 4.1]{RW21}, averaging over the shared isometry design yields \smash{$\rho_{RB}=\frac{\id_{RB}}{d_R d_B}$}, so the lower bound \smash{$I_\infty^*(R:B)_\rho$} vanishes. The nontrivial Page curve in this model thus reflects correlations between copies that the single-copy state alone does not determine.} 
After the Page time, the entropy of Hawking's state exceeds the (thermodynamic) entropy of the remaining black hole, which we identify with $\log d_B$~\cite{Almheiri2020review,RW21}, whereas a pure $\rho_{RB}$ requires $H(R)_\rho=H(B)_\rho\leq\log d_B$. Hence, if $\rho_{RB}$ is pure, $\rho_R$ cannot be Hawking's state, as in the interpretation of~\cite{Almheiri2020review}. If, on the other hand, $\rho_R$ is Hawking's state, as argued in~\cite{MM21,RW21}, then $\rho_{RB}$ must be mixed.
Finally, we remark that the physical interpretation of replica wormholes, and in particular their implications for the independence of identically prepared systems, remains a subject of discussion~\cite{LiuVardhan20,Maxfield22,AntoniniEtAl25,Klinger26}.

\paragraph{Main results.} The main results in this manuscript are the following:
\begin{enumerate}[(a)]
\item We prove that replica entanglement equals entanglement cost, i.e.,~for any density matrix $\rho_{AB}$ we have  $I_\infty^*(A:B)_\rho = E_C(\rho)$. This is surprising as it yields a novel formula and characterization for the entanglement cost. We refer to~\cref{thm_new_formula_EC} for the precise result. \label{res_a}
\item The key ingredient for Result~\eqref{res_a} is a new superadditivity property of the entanglement cost showing that $E_C(\rho_{AA'BB'}) \geq E_C(\rho_{AB} \otimes \rho_{A'B'})$ for any density matrix $\rho_{AA'BB'}$. We refer to~\cref{thm:main} for the exact result. \label{res_b}
\item To prove Result~\eqref{res_b} we construct a decorrelation channel that removes correlations with an arbitrary reference when the system marginal is a tensor power, while increasing entanglement by at most a sublinear amount. The exact result can be found in~\cref{sec_superadditivity}.
\end{enumerate}

\paragraph{Structure.}
In~\cref{sec_superadditivity} we prove the new superadditivity property which is valid for various entanglement measures, including entanglement cost, regularized relative entropy of entanglement, and regularized classical-squashed entanglement. The proof uses a specific channel defined in~\cref{sec:decorrelation-channel} that removes correlations without substantially increasing the entanglement. In~\cref{sec_RE_EC} we apply the superadditivity property to prove that replica entanglement equals entanglement cost.


\section{Superadditivity-like property of entanglement cost} \label{sec_superadditivity}
The trace distance is denoted by $\Delta(\rho,\sigma):=\frac12\|\rho-\sigma\|_1$ and we use the same notation
for subnormalized positive operators. 
The identity operator and identity channel are denoted by $\id$ and $\mathcal I$, respectively.
Unsubscripted norms are operator norms for matrices and Euclidean norms for vectors.
Let $E(\cdot)$ be a finite nonnegative function on bipartite density matrices.
We impose the following three assumptions on $E(\cdot)$.
\begin{enumerate}
\item\label{ass:abstract-basic}
\textbf{Convexity and LOCC monotonicity.}
$E(\cdot)$ is convex and nonincreasing under local operations and classical communication (LOCC).
\item\label{ass:abstract-tensor}
\textbf{Subadditivity and normalization.}
For $\rho\in\St(AB)$, $\omega\in\St(A'B')$, and a maximally entangled state
$\Phi_D$ of Schmidt rank $D$, we have
\begin{align}\label{eq:abstract-tensor}
 E(\rho\otimes\omega)\le E(\rho)+E(\omega) 
 \qquad \textnormal{and} \qquad E(\Phi_D)=\log D \, ,
\end{align}
where the entanglement is evaluated across $AA':BB'$.
\item\label{ass:abstract-local-continuity}
\textbf{Local continuity with logarithmic dimension dependence.}
Let Alice hold $X$, let Bob hold $BY$, and put $d=\dim B$.
Any pure states $\ket{\Psi}_{XBYZ}, \ket{\Phi}_{XBYZ}$ satisfying $\Psi_{YZ}=\Phi_{YZ}$ and $\|\ket\Psi-\ket\Phi\|\le\varepsilon\le1$ obey
\begin{align}\label{eq:abstract-local-continuity}
 \left|E\big(\tr_Z[\proj{\Psi}]\big)-E\big(\tr_Z[\proj{\Phi}]\big)\right|
 \le f_d(\varepsilon):=\frac{4\varepsilon}{1+\varepsilon}\log d+2h\!\left(\frac{\varepsilon}{1+\varepsilon}\right),
\end{align}
where $h(x):=-x\log x-(1-x)\log(1-x)$ is the binary entropy. The bound is independent of the dimensions of $X,Y$, and $Z$.\footnote{Assumption~\ref{ass:abstract-local-continuity} sharpens the ordinary continuity bound in~\cref{lem:abstract-regularized-continuity} by replacing the dimension of Bob’s whole system with the dimension of the part the perturbation touches, even when that part is correlated with the rest.} 
\end{enumerate}
\begin{example}
Entanglement of formation~\cite{bennett_mixed-state_1996}, classical squashed entanglement~\cite{DHHHOW09}, and the relative entropy of entanglement~\cite{VPR97} satisfy Assumptions~\ref{ass:abstract-basic}--\ref{ass:abstract-local-continuity}, as shown in~\cref{app:abstract-entanglement}.
\end{example}

By subadditivity, the limit defining the regularization of $E$ exists and satisfies
\begin{align}\label{eq:abstract-regularization}
 E^\infty(\rho)
 :=\lim_{n\to\infty}\frac1nE(\rho^{\otimes n})
 \overset{\textnormal{Fekete's lemma}}{=}
 \inf_{n\ge1}\frac1nE(\rho^{\otimes n}) \, .
\end{align}

\begin{theorem}\label{thm:main}
Let $E(\cdot)$ satisfy Assumptions~\ref{ass:abstract-basic}--\ref{ass:abstract-local-continuity}
above. For every density matrix $\rho_{A_1A_2B_1B_2}$,
\begin{equation}\label{eq:main}
 E^\infty(\rho_{A_1A_2B_1B_2})
 \ge E^\infty(\rho_{A_1B_1}\otimes\rho_{A_2B_2}) \, ,
\end{equation}
with bipartition $A_1A_2:B_1B_2$ on both sides.
\end{theorem}
For the relative entropy of entanglement an alternative proof of~\cref{eq:main} based on the exponential de Finetti theorem and properties of almost-iid states is given in~\cite[Corollary~5.2]{MSR_stein_26}.
Independent and concurrent work~\cite{Lukas_draft} shows~\cref{eq:main} for the entanglement cost with a totally different proof technique. 
The main ingredient of the proof of~\cref{thm:main} is~\cref{lem:decorrelation}. It proves the existence of a decorrelation map that simultaneously satisfies:
\begin{enumerate}[(i)]
\item \textbf{Decorrelation property:} It removes correlations with a reference system (see~\cref{eq:decorrelation});
\item \textbf{Stability property:} It does not substantially increase the entanglement (see~\cref{eq:stability}).
\end{enumerate}
Either property alone is easy to achieve. The difficulty is to achieve both with the same channel.

\begin{lemma}[Decorrelation lemma]\label{lem:decorrelation}
Let $\sigma_{AB}=\sum_{i=1}^r p_i\proj i \in \St(A\otimes B)$ have full rank and simple spectrum, i.e.~$p_1>\cdots>p_r>0$. There are channels $(\mathcal D_n^\sigma)_{n \in \mathbb{N}}$ such that
\begin{align}
 \sup_{\zeta:\,\zeta_{A^nB^n}=\sigma^{\otimes n}}
 \Delta\bigl((\mathcal D_n^\sigma\otimes\mathcal I_R)(\zeta),
                   \sigma^{\otimes n}\otimes\zeta_R\bigr)
 &=O_\sigma\!\left((\ln\ln n)^{-1/2}\right)=o(1)
       \label{eq:decorrelation}
 \end{align}
uniformly over all finite reference systems $R$.
If $E(\cdot)$ satisfies Assumptions~\ref{ass:abstract-basic}--\ref{ass:abstract-local-continuity}, then for any $\eta_{A^nA'B^nB'} \in \St(A^n \otimes A' \otimes  B^n \otimes B')$ we have
\begin{equation}\label{eq:stability}
 E\big( (\mathcal D_n^\sigma\otimes\mathcal I_{A'B'})(\eta)\big)\le E(\eta)+O_\sigma\big(\sqrt n\log^2(n+1)\big) \, .
\end{equation}
\end{lemma}
The decorrelation channel $\mathcal{D}^{\sigma}_n$ is constructed in~\cref{sec:decorrelation-channel} and its stability and decorrelation properties are proved in~\cref{sec_proof_stability,sec:proof-decorrelation}, respectively.

\begin{proof}[Proof of \cref{thm:main}]
Put $\rho_1=\rho_{A_1B_1}$ and $\rho_2=\rho_{A_2B_2}$, first
assuming that $\rho_1$ has full rank and simple spectrum.
Here $\mathcal D_n^{\rho_1}$ acts on $A_1^nB_1^n$ and as the identity
on the reference $A_2^nB_2^n$. Thus
\begin{align}
\Delta\big(\mathcal D_n^{\rho_1}(\rho^{\otimes n}),\rho_1^{\otimes n}\otimes\rho_2^{\otimes n})\overset{\textnormal{\Cshref{eq:decorrelation}}}{=}o(1) \, . \label{eq_close}
\end{align}
Put $\varepsilon_n=\Delta(\mathcal D_n^{\rho_1}(\rho^{\otimes n}),
\rho_1^{\otimes n}\otimes\rho_2^{\otimes n})$ and
$D=\dim(A_1A_2B_1B_2)$. For all sufficiently large $n$,
$\varepsilon_n\le1/2$. Put $\xi_n=\sqrt{2\varepsilon_n}$.
The output dimension is $D^n$, so
\cref{lem:abstract-regularized-continuity} bounds the continuity error by
\begin{align} \label{eq_continuity_helper}
 f_{D^n}(\xi_n)
 =\frac{4n \xi_n}{1+\xi_n}\log D
   +2h\!\left(\frac{\xi_n}{1+\xi_n}\right)
=o(n) \, .
\end{align}
Consequently,
\begin{align}
 E(\rho_1^{\otimes n}\otimes\rho_2^{\otimes n})
 \overset{\textnormal{\Cshref{lem:abstract-regularized-continuity,eq_close,eq_continuity_helper}}}{\le}
 E\big(\mathcal D_n^{\rho_1}(\rho^{\otimes n})\big)+o(n)
 \overset{\textnormal{\Cshref{eq:stability}}}{\le}
 E(\rho^{\otimes n})+o(n)\, .\label{eq:main-reduction}
\end{align}
Dividing by $n$, taking $n\to\infty$, and using
\cref{eq:abstract-regularization} proves the assertion in this case.

For general $\rho_1=\sum_{i=1}^r\lambda_i\proj i$, written in a complete
eigenbasis with $r=\dim(A_1B_1)$ and nonincreasing $\lambda_i\ge0$,
choose a density matrix $\nu=\sum_i v_i\proj i$ with
$v_1>\cdots>v_r>0$ and $\sum_i v_i=1$. For $0<t\le1$, the first marginal of
$\rho^{(t)}=(1-t)\rho+t\nu\otimes\rho_2$ has eigenvalues
$(1-t)\lambda_i+tv_i$, which are positive and strictly decreasing
for every such $t$. Hence, 
\begin{align}
 E^\infty(\rho)
 \overset{\textnormal{\Cshref{lem:abstract-regularized-continuity}}}{=}
 \lim_{t\downarrow0}E^\infty(\rho^{(t)})
 \overset{\textnormal{proved case}}{\ge}
 \lim_{t\downarrow0}E^\infty\Big(\big((1-t)\rho_1+t\nu\big)\otimes\rho_2\Big)
 \overset{\textnormal{\Cshref{lem:abstract-regularized-continuity}}}{=}
 E^\infty(\rho_1\otimes\rho_2)\, .
\end{align}
\end{proof}

\begin{corollary} \label{cor_equal_marginals}
Let $E(\cdot)$ satisfy the Assumptions of~\cref{thm:main}.
If every pair marginal of $\rho_{A^mB^m}$ equals $\sigma_{AB}$, then
$E^\infty(\rho_{A^mB^m})\ge mE^\infty(\sigma_{AB})$.
\end{corollary}
\begin{proof}
Apply~\cref{thm:main} to one pair and its complement. At each subsequent
step the complement includes the pairs already separated off. After $m-1$
steps this gives
\begin{align}
 E^\infty(\rho)\overset{\textnormal{\Cshref{thm:main}}}{\ge}
 E^\infty(\sigma^{\otimes m})
 \overset{\textnormal{\Cshref{eq:abstract-regularization}}}{=}mE^\infty(\sigma)\, .
\end{align}
\end{proof}


\subsection{The decorrelation channel}\label{sec:decorrelation-channel}
Write $C=AB$, $r=\dim C$, and $d_B=\dim B$. For $r=1$, take
$\mathcal D_n^\sigma=\mathcal I$. For the remainder of the proof, assume $r\ge2$. Put
\begin{equation}\label{eq:parameters}
 k=\max\{1,\lfloor\sqrt n\,\ln(n+1)\rfloor\},\qquad N=n+k \qquad \textnormal{and} \qquad 
 \ell_n=\lceil\log(n+1)\rceil.
\end{equation}
Here $1\le k\le n$, since $\ln(n+1)\le\sqrt n$ for $n\ge1$.
Consider the symmetrization map
\begin{equation}\label{eq:resampling}
 \SYM_N(V)=\frac1{N!}\sum_{\omega\in S_N}U_\omega VU_\omega^\dagger  \, ,
\end{equation}
where $S_{N}$ is the symmetric group on $N$ elements and $U_\omega$ permutes pairs and factors as $U_\omega^A\otimes U_\omega^B$, so $ \SYM_N(\cdot)$ is LOCC. 
\begin{definition}
The \emph{decorrelation channel} is defined as
\begin{equation}\label{eq:deorrelation}
\mathcal D_n^\sigma
:=\tr_{n+1,\ldots,N}\circ\mathcal T_N^{\ell_n}
                     \circ\SYM_N\circ\mathcal A_n \, ,
\end{equation}
where $\mathcal A_n$ is an \emph{appending channel} defined in~\cref{eq:appending} and $\mathcal T_N$ is a \emph{thermal channel} defined in~\cref{eq:thermal-channel}.\footnotemark
\end{definition}
\footnotetext{The notation $\mathcal T_N^{\ell_n}$ means $\ell_n$ consecutive applications of $\mathcal T_N$.}
The input and output spaces of these channels are
\begin{align}
C^{\otimes n} 
\overset{\mathcal A_n}{\longrightarrow} C^{\otimes N} 
\overset{\SYM_N}{\longrightarrow}  C^{\otimes N}
\overset{\mathcal T_N^{\ell_n}}{\longrightarrow}  C^{\otimes N}
\overset{\tr_{n+1,\ldots,N}}{\longrightarrow}  C^{\otimes n} \, .
\end{align}
To shorten notation we use $ \mathcal B_n:=\SYM_N\circ\mathcal A_n$.
For a basis string of $n$ pairs, its count vector is $x=(x_1,\ldots,x_r)$,
where $x_i$ is the number of positions that hold $\ket{i}$.\footnote{For example the state $\ket{1223232}$ has count $(1,4,2)$, because it contains one $1$, four $2$s, and two $3$s.} 
Thus the set of possible count vectors for $s$ pairs is $\mathcal X_s:=\{x\in\mathbb Z_{\ge0}^r:\sum_{i=1}^r x_i=s\}$.
Let $\Pi_{n,x}$ be the projector onto the span of all strings with count vector $x$. Measuring the count exactly means measuring the projectors $\Pi_{n,x}$ with $x \in \mathcal X_n$. Define the probability distribution
\begin{equation}\label{eq:multinomial}
 \mu_n(x):=\tr[\Pi_{n,x}\sigma^{\otimes n}]=\frac{n!}{\prod_i x_i!}\prod_i p_i^{x_i} \qquad \textnormal{for} \qquad x\in\mathcal X_n \, ,
\end{equation}
extended by zero outside $\mathcal X_n$.
\begin{remark}[Shuffling alone does not suffice] \label{ex_Shuffling_does_not_suffice}
For $n=2$ and $r=2$ there are four strings $\ket{11}, \ket{12}, \ket{21}, \ket{22}$ and three count vectors $(2,0), (1,1), (0,2)$. The projector $\Pi_{n,(1,1)}$ projects onto the span of $\ket{12}$ and $\ket{21}$ and $\mu_2((1,1))=2 p_1 p_2$.
Moreover,
\begin{align}
 \SYM_2(\proj{12})
 =\SYM_2(\proj{21})
 =\frac12(\proj{12}+\proj{21}) \, .
\end{align}
Shuffling forgets the order, but preserves the count. A reference that knew the number of $1$'s still knows it afterwards. 
\end{remark}
\Cref{ex_Shuffling_does_not_suffice} shows that shuffling preserves the count and hence any correlations between the count and the
reference. This motivates the appending channel, which draws a fresh target count independently of the input and reference.

\subsubsection{Appending channel}

First consider an input with a definite count $x$, meaning that all basis strings in its support have count $x$.
The appending step draws a fresh $Y\sim\mu_N$ and appends $Y_i-x_i$ copies of $\ket i$, provided all these numbers are nonnegative. Thus the new count is $Y$ on acceptance.
When the input marginal is $\sigma^{\otimes n}$, its count $X$ has law
$\mu_n$. The mean increment $\mathbb E(Y_i-X_i)=kp_i$ then dominates
its $O(\sqrt n)$ standard deviation, so rejection is rare. 
The following instrument extends this rule coherently to superpositions
of counts. For $m\in\mathcal X_k$ define
\begin{align}
 K_m:=\sum_{x\in\mathcal X_n}\sqrt{\mu_N(x+m)}\,\Pi_{n,x}, \quad 
 \ket{w_m}:=\ket1^{\otimes m_1}\otimes\cdots\otimes\ket r^{\otimes m_r} \quad \textnormal{and} \quad
       \psi_m:=\proj{w_m}\, .\label{eq:product-word}
\end{align}
Fix local states $\xi_A,\xi_B$ and put $\chi_N=\xi_A^{\otimes N}\otimes\xi_B^{\otimes N}$. The \emph{appending channel} is now defined as
\begin{equation}\label{eq:appending}
 \mathcal A_n(V):=\underbrace{\sum_{m\in\mathcal X_k}K_mVK_m\otimes\psi_m}_{\textnormal{accepted outcomes}}
 +\underbrace{\tr\!\left[\left(\id-\sum_{m\in\mathcal X_k}K_m^2\right)V\right]\chi_N}_{\textnormal{rejected outcomes}}\, .
\end{equation}
The pointer implementation in the proof of~\cref{lem_appending_entanglement}
shows that $\mathcal A_n$ is completely positive and trace preserving.

\Needspace{14\baselineskip}
\begin{example}[Illustration of the appending channel]\label{ex:appending-two-levels}
Take $r=2$, $(p_1,p_2)=(4/5,1/5)$, $n=2$ and $k=1$, so $N=3$.
Consider the input $\ket{12}$ with count $x=(1,1)$. First draw a fresh target count $Y\sim\mu_3$.
The outcome is accepted if this target can be reached by appending
one pair without changing the two existing pairs:
\begin{align*}
\begin{array}{c|c|l}
 Y&\mu_3(Y)&\textnormal{Action}\\ \hline
 (3,0)&p_1^3=64/125&\textnormal{reject: would require removing the existing }2\\
 (2,1)&3p_1^2p_2=48/125&\textnormal{accept: append }\ket1\\
 (1,2)&3p_1p_2^2=12/125&\textnormal{accept: append }\ket2\\
 (0,3)&p_2^3=1/125&\textnormal{reject: would require removing the existing }1
\end{array}
\end{align*}
The appended count is $m=Y-x$, so the accepted choices are $m=(1,0)$ and $m=(0,1)$. For example, $Y=(2,1)$ appends $\ket1$ to give $\ket{121}$. Hence, we have
\begin{align}
\mathcal{A}_2\big(\proj{12}\big) = \underbrace{\frac{48}{125} \proj{121} + \frac{12}{125} \proj{122}}_{\textnormal{accept}} + \underbrace{\frac{65}{125} \chi_3}_{\textnormal{reject}} \, .
\end{align}
\end{example}
The two-level examples illustrate the channel on a single qubit $C$.
Since $r=\dim A\,\dim B=2$, one party is one-dimensional. \Cref{rmk_count_measurement}
illustrates the entanglement issue when both parties hold qubits.

We choose $k$ so that count resampling succeeds with high probability while its entanglement cost remains sublinear. For this we need to choose $\sqrt n\ll k\ll n$, i.e.~\smash{$\frac{k}{\sqrt n}\longrightarrow\infty$} and \smash{$\frac{k}{n}\longrightarrow0$}.
The lower bound makes rejection rare (as explained in~\cref{sec:decorrelation-counts}).
The upper bound keeps the entanglement contributed by the appended pairs, at most $k\log d_B$, sublinear in $n$.
The choice in~\cref{eq:parameters} satisfies both conditions and makes
$k=O(\sqrt n\log(n+1))$.

An exact count measurement need not be LOCC (see~\cref{rmk_count_measurement}).
The filters $K_m$ compare the input count coherently with a broad pointer.
Each controlled shift of the pointer is close to a shift on Alice's side alone, which bounds the entanglement increase as shown in~\cref{lem_appending_entanglement}.

\subsubsection{Thermal channel}
In the classical setting, drawing a fresh count $Y\sim\mu_N$ and then shuffling uniformly produces an iid string independent of the reference, up to the rejection error. Since this error vanishes, appending and shuffling would suffice to achieve decorrelation.
In the quantum case this is different.
As explained in~\cref{rem:why-thermal} below, phase correlations with the reference system (that are invisible in the eigenbasis of $\sigma$) can survive appending and shuffling. Hence, we need to apply the thermal channel to remove these remaining correlations.

\begin{example}[Why cooling is needed]\label{rem:why-thermal}
Take $(p_1,p_2)=(4/5,1/5)$. For each of the $n$ input pairs,
independently choose a fair sign and prepare
\begin{align}
 \ket{\phi_\pm}:=\frac{2\ket1\pm\ket2}{\sqrt5}\, .
\end{align}
Let the reference $R$ remember only which sign occurred more often,
recording $B=+1$ or $-1$. In a tie, choose $B$ by an independent fair coin.
Since $\frac12(\proj{\phi_+}+\proj{\phi_-})=\sigma$, averaging these
independent preparations gives exactly $\sigma^{\otimes n}$.
The signs are invisible in the $\{\ket1,\ket2\}$ basis. In contrast,
measuring $\ket{\phi_+}$ or $\ket{\phi_-}$ in the basis
$\ket\pm=(\ket1\pm\ket2)/\sqrt2$ gives outcome $+$ with probability
$9/10$ or $1/10$, respectively.

Now append $k$ pairs, shuffle, and discard the extra $k$ pairs, omitting the thermal channel.
Measure the remaining pairs in the $\pm$ basis and let $Q$ count the $+$ outcomes.

On accepted runs, the dependence on the majority sign is visible in the mean
\begin{align}\label{eq:phase-count-means}
 \mathbb E(Q\mid B=\pm1,\textnormal{acceptance})
 =\frac n2\pm\frac25\sqrt{\frac{2n}{\pi}}+o(\sqrt n)\, .
\end{align}
\Cref{app:why-thermal} derives these means and shows that the rescaled count
$(2Q-n)/\sqrt n$ has second moment one on acceptance (\cref{eq:phase-second-moment}).
Together these facts give a positive lower bound on the trace distance from every product with the original reference marginal.
We return to this preparation in~\cref{ex:thermal-majority}, now including the thermal channel.
\end{example}
Cooling can remove this surviving correlation. 
To formalize it, let Alice's bath $D$ have basis $\{\ket0\}\cup\{\ket{ij}:i<j\}$. Prepare each bath independently in the same thermal state
\begin{equation}\label{eq:bath}
 \tau=\frac{1}{c}\left(\proj0+\sum_{i<j}\frac{p_j}{p_i}\proj{ij}\right)
 \qquad \textnormal{with} \qquad  c=1+\sum_{i<j}\frac{p_j}{p_i}\, 
\end{equation}
and let $h_a=L_a/\sqrt N$ be the interaction between pair $C_a$ and the bath, where
\begin{equation}\label{eq:hamiltonian}
 L_a:=\sum_{i<j} \big(\ket i\bra j_{C_a}\otimes\ket{ij}\bra{0}_D
       +\ket j\bra i_{C_a}\otimes\ket0\bra{ij}_D\big)
 \qquad\textnormal{and}\qquad H_N:=\sum_{a=1}^N h_a \, .
\end{equation}
A collision draws $t\ge0$ with density $\ee^{-t}$, applies
$\ee^{-\ci tH_N}$, and discards the bath, i.e., we define the \emph{thermal channel} as
\begin{equation}\label{eq:thermal-channel}
 \mathcal T_N(V):=\int_0^\infty\ee^{-t} \tr_D[\ee^{-\ci tH_N}(V\otimes\tau)\ee^{\ci tH_N}]\,\di t \, ,
\end{equation}
which is completely positive and trace preserving.

\begin{example}[Illustration of the thermal channel]\label{ex:thermal-three-pairs}
Take $r=2$, $(p_1,p_2)=(4/5,1/5)$ and $N=3$ as in \cref{ex:appending-two-levels}, and consider the input $\ket{111}$. Then
$\tau=\frac{4}{5}\proj0+\frac{1}{5}\proj{12}$. Put \smash{$\ket{\varphi}:=\frac{1}{\sqrt{3}}(\ket{211}+\ket{121}+\ket{112})$}.
Observe that
\begin{align}
H_3
\overset{\textnormal{\Cshref{eq:hamiltonian}}}{=}\frac{1}{\sqrt{3}}\sum_{a=1}^3 \big( \ket{1}\bra{2}_{C_a} \otimes \ket{12}\bra{0}_D + \ket{2}\bra{1}_{C_a} \otimes \ket{0}\bra{12}_D \big) \, , \label{eq_H3}
\end{align}
which yields $H_3(\ket{111}\otimes\ket{0}_D)=0$,
$H_3(\ket{111}\otimes\ket{12}_D)=\ket{\varphi}\otimes\ket{0}_D$, and
$H_3(\ket{\varphi}\otimes\ket{0}_D)=\ket{111}\otimes\ket{12}_D$. Expanding the matrix exponential as a power series gives
\begin{align}
\ee^{- \ci t H_3}(\ket{111}\otimes\ket{0}_D) &= \ket{111} \otimes \ket{0}_D \qquad \textnormal{and}  \label{eq_example_thermal1} \\
 \ee^{-\ci tH_3}(\ket{111}\otimes\ket{12}_D)
&=\cos t\,\ket{111}\otimes \ket{12}_D - \ci\sin t\,\ket{\varphi}\otimes\ket{0}_D\, . \label{eq_example_thermal2}
\end{align}
Therefore, we have
\begin{align}
\mathcal T_3(\proj{111})
\overset{\textnormal{\Cshref{eq:thermal-channel}}}&{=}  \int_0^\infty\ee^{-t} \tr_D[\ee^{-\ci tH_3}(\proj{111} \otimes\tau)\ee^{\ci tH_3}]\,\di t\notag\\
\overset{\textnormal{\Cshref{eq_example_thermal1,eq_example_thermal2}}}&{=} \!\! \int_0^\infty\!\ee^{-t} \Big( \frac{4}{5} \proj{111}\! +\! \frac{1}{5} \cos^2(t) \proj{111} \!+\! \frac{1}{5} \sin^2(t) \proj{\varphi} \Big) \di t\notag\\
 &=\frac{23}{25}\proj{111}+\frac{2}{25}\proj{\varphi} \, .
\end{align}
Thus the input stays unchanged with probability $\frac{23}{25}$, while with probability $\frac{2}{25}$ the bath creates one $2$, coherently shared among the three positions. 
\end{example}

For every $i<j$, we have
\begin{align}
 \big[\sigma\otimes\tau,\ket i\bra j\otimes\ket{ij}\bra0\big]
=
 \left(p_i\frac{p_j}{cp_i}-p_j\frac1c\right)
 \ket i\bra j\otimes\ket{ij}\bra0
 =0 
\end{align}
which implies
\begin{equation} \label{eq_commute_dss}
 [H_N,\sigma^{\otimes N}\otimes\tau]=0 \, .
\end{equation}
We next observe that
\begin{align}
 \mathcal T_N(\sigma^{\otimes N})
 \overset{\textnormal{\Cshref{eq:thermal-channel}}}{=}
 \int_0^\infty\ee^{-t} \tr_D[\ee^{-\ci tH_N}(\sigma^{\otimes N}\otimes\tau)  \ee^{\ci tH_N}]\,\di t 
 \overset{\textnormal{\Cshref{eq_commute_dss}}}{=}
 \int_0^\infty\ee^{-t}\tr_D[\sigma^{\otimes N}\otimes\tau]\,\di t
= \sigma^{\otimes N}. \label{eq_stationary}
\end{align}
\subsection{Proof of the stability property (see~\cref{eq:stability})}\label{sec_proof_stability}
Throughout this section $E$ satisfies Assumptions~\ref{ass:abstract-basic}--\ref{ass:abstract-local-continuity}.
To prove~\cref{eq:stability}, we bound the entanglement increase under
appending and then under one thermal collision.
\begin{remark}[A count measurement need not be LOCC] \label{rmk_count_measurement}
Let $n=1$ and let the eigenbasis of a two-qubit pair be a Bell basis,
with $\ket{\bar 1}=\ket{\Phi^+}$ and $\ket{\bar 2}=\ket{\Phi^-}$, where
$\ket{\Phi^\pm}=(\ket{00}\pm\ket{11})/\sqrt2$.
The input $\ket{00}=(\ket{\bar 1}+\ket{\bar 2})/\sqrt2$ has no entanglement.
Here the projective (L\"uders) count measurement leaves $\ket{\Phi^+}$ or
$\ket{\Phi^-}$ with probability $1/2$ each. If Alice keeps the outcome, she can apply a local
phase correction to obtain $\ket{\Phi^+}$ in either case. This creates
one ebit from a product input, so the instrument cannot be LOCC.
Reading just the Bell label already requires entangled rank-one POVM
effects. This also rules out LOCC, since every LOCC effect is separable.
\end{remark}
We implement the count filters using a pointer prepared in a broad
superposition. Each controlled shift is then close to a fixed shift
on Alice's pointer, which costs no entanglement.
\begin{lemma}
\label{lem_appending_entanglement}
Let $\mathcal A_n$ be the appending channel defined in~\cref{eq:appending}.
For every $\eta\in\St(A^n \otimes A' \otimes B^n \otimes B')$ and all sufficiently large $n$,
\begin{equation}\label{ecost:pointer-bound}
 E\big((\mathcal A_n\otimes\mathcal I_{A'B'})(\eta)\big)
 \le E(\eta)+n f_{d_B}(e_N)+k\log d_B \, ,
\end{equation}
where $e_N$, defined in~\cref{eq_def_eN}, satisfies $e_N=O(N^{-1/2})$, and $f_{d_B}$ is defined in~\cref{eq:abstract-local-continuity}.
\end{lemma}
\begin{proof}
Write $\ket{a_s}=\sum_{y\in\mathcal X_s}\sqrt{\mu_s(y)}\ket y$ and let  Alice prepare $\ket{a_N}$. For each physical pair $b$, apply the controlled shift
\begin{align}
 V_b=\sum_i\proj i_{C_b}\otimes T_i 
 \qquad \textnormal{with} \qquad  T_i\ket z=\ket{z-e_i} \, .
\end{align}
Here $e_i$ is the $i$th standard basis vector of $\mathbb Z^r$.
Each $T_i:D_{b-1}\to D_b$ is an isometry, hence so is $V_b$, where
$D_b=\operatorname{span}\{\ket z:z\in\mathbb Z^r,\ -b\le z_i\le N\}$.
Define the channel before pointer measurement by
\[
 \mathcal V_n(\rho):=V_n\cdots V_1
       (\rho\otimes\proj{a_N})V_1^\dagger\cdots V_n^\dagger.
\]
It retains Alice's pointer; identities on reference registers are implicit.
On input count $x$, the final pointer is shifted by $-x$, so its
measurement gives
\begin{align}\label{eq:pointer-kraus}
 (\id\otimes\bra m)V_n\cdots V_1(\id\otimes\ket{a_N})
 =\sum_x\sqrt{\mu_N(x+m)}\Pi_{n,x}
 \overset{\textnormal{\Cshref{eq:product-word}}}{=}K_m \, .
\end{align}
Thus an accepted pointer outcome $m\in\mathcal X_k$ leaves a physical
input $\rho$ in the unnormalized state $K_m\rho K_m$.
Appending $\psi_m$ on that outcome gives the corresponding accepted
term in~\cref{eq:appending}. On rejection, discard the physical input
and prepare $\chi_N$, leaving any reference registers untouched.
This realizes $\mathcal A_n$ as a completely positive, trace-preserving map.

For $Y\sim\mu_N$ we have
\begin{align}
\bra{a_{N-1}} T_i \ket{a_N}
= \sum_{y \in \mathcal{X}_N} \sqrt{\mu_N(y) \mu_{N-1}(y-e_i)}
= \sum_{y \in \mathcal{X}_N} \mu_N(y) \sqrt{\frac{y_i}{N p_i}}
= \mathbb E\big(\sqrt{Y_i/(Np_i)} \big)\, , \label{eq_multinomial_id}
\end{align}
where the second step uses the  multinomial identity $\mu_{N-1}(y-e_i)=y_i\mu_N(y)/(Np_i)$. 
Hence, we have
\begin{align}
 \norm{T_i\ket{a_N}-\ket{a_{N-1}}}^2
 &= \norm{T_i \ket{a_N}}^2 + \norm{\ket{a_{N-1}}}^2 - 2 \mathrm{Re} \bra{a_{N-1}} T_i \ket{a_N}
\overset{\textnormal{\Cshref{eq_multinomial_id}}}{=} 2-2\mathbb E\big(\sqrt{Y_i/(Np_i)} \big)\notag\\
 \overset{\mathbb E(Y_i)=Np_i}&{=}\mathbb E\left( \big(1-\sqrt{Y_i/(Np_i)}\big)^2 \right) 
 \leq \E\left( \big(1- \tfrac{Y_i}{N p_i} \big)^2 \right) 
 =\frac{\mathrm{Var}(Y_i)}{(N p_i)^2}
= \frac{1-p_i}{Np_i} \, , \label{eq:pointer-root-distance}
\end{align}
where the inequality step uses $(1-\sqrt u)^2 \le (1-u)^2$ for $u \geq 0$.
Consequently
\begin{align} \label{eq_def_eN}
e_N:=\max_i\norm{(T_i-T_r)\ket{a_N}}=O(N^{-1/2}) \, .
\end{align}
Choose a purification $\ket\psi$ of $\eta$ using a register $Z$, and put
$\ket{\Psi_0}=\ket\psi\otimes\ket{a_N}$.
Compare the actual step $\ket{\Psi_b}=V_b\ket{\Psi_{b-1}}$ with
$\ket{\Phi_b}=(\id\otimes T_r)\ket{\Psi_{b-1}}$, which applies a fixed
shift to Alice's pointer. We write $\Psi_b,\Phi_b$ for the corresponding
pure-state density matrices and trace out $Z$ when evaluating $E$.
Expand
$\ket\psi=\sum_{\mathbf i}\ket{\mathbf i}\ket{\phi_{\mathbf i}}$,
where $\sum_{\mathbf i}\|\phi_{\mathbf i}\|^2=1$.
The previous pointer shifts commute and preserve vector norms. Thus
\begin{align}
 \|\ket{\Psi_b}-\ket{\Phi_b}\|^2
 &\overset{\textnormal{orthogonal eigenvector strings}}{=}
 \sum_{\mathbf i}\|\phi_{\mathbf i}\|^2
       \|(T_{i_b}-T_r)\ket{a_N}\|^2
 \overset{\textnormal{\Cshref{eq_def_eN}}}{\le}e_N^2.
 \label{eq:pointer-step-distance}
\end{align}

Both shifts preserve the $R_bZ$ marginal, where
$R_b=B_1\cdots B_{b-1}B_{b+1}\cdots B_nB'$, since they act
isometrically on its complement. Assumption~\ref{ass:abstract-local-continuity}
therefore applies with $X=A^nA'D_b$, $B=B_b$, and $Y=R_b$, so $d=d_B$.
The comparison shift $T_r$ acts only on Alice's pointer and is
reversible locally on its image. LOCC monotonicity in both directions
gives $E(\tr_Z\Phi_b)=E(\tr_Z\Psi_{b-1})$.
For sufficiently large $n$, $e_N\le1$, hence
\begin{align}\label{eq:abstract-pointer-increment}
 E(\tr_Z\Psi_b)-E(\tr_Z\Psi_{b-1})
 \overset{\textnormal{local isometry}}{=}
 E(\tr_Z\Psi_b)-E(\tr_Z\Phi_b)
 \overset{\textnormal{\Cshref{eq:abstract-local-continuity,eq:pointer-step-distance}}}{\le}
 f_{d_B}(e_N).
\end{align}
Here $\tr_Z\Psi_n=\mathcal V_n(\eta)$, while
$E(\tr_Z\Psi_0)=E(\eta\otimes\proj{a_N})=E(\eta)$ because
Alice can prepare and discard the uncorrelated initial pointer locally.
Hence,
\begin{align}\label{eq:abstract-pointer}
 E(\mathcal V_n(\eta))-E(\eta)
 =\sum_{b=1}^n\big( E(\tr_Z\Psi_b)-E(\tr_Z\Psi_{b-1})\big)
 \overset{\textnormal{\Cshref{eq:abstract-pointer-increment}}}{\le} n f_{d_B}(e_N).
\end{align}

Give Alice and Bob a fixed entangled pair $\Phi_{d_B^k}$. On acceptance,
Alice prepares both halves of $\ket{w_m}$ locally and uses this resource
to teleport Bob's $k$ registers~\cite{bennett_teleportation_1993}.
On rejection they discard it. With this resource, measuring the pointer,
handling either outcome and discarding the record form a deterministic LOCC channel. Thus
\begin{align}\label{eq:abstract-appending}
 E((\mathcal A_n\otimes\mathcal I_{A'B'})(\eta))
 \overset{\textnormal{LOCC}}{\le}
 E(\mathcal V_n(\eta)\otimes\Phi_{d_B^k})
 \overset{\textnormal{\Cshref{eq:abstract-tensor,eq:abstract-pointer}}}{\le}
 E(\eta)+n f_{d_B}(e_N)+k\log d_B.
\end{align}
This proves~\cref{ecost:pointer-bound} for arbitrary mixed inputs,
using deterministic LOCC monotonicity.
\end{proof}

\begin{lemma}\label{lem_thermal_entanglement}
For the thermal channel in~\cref{eq:thermal-channel}, every
$\rho\in\St(A^N \otimes A' \otimes B^N \otimes B')$ and all sufficiently large $N$,
\begin{equation}\label{ecost:total-bound}
 E\big((\mathcal T_N\otimes\mathcal I_{A'B'})(\rho)\big)
 \le E(\rho)+C_{r,d_B}\sqrt N\log(N+1) \, ,
\end{equation}
where the constant $C_{r,d_B}$ depends only on $r$ and $d_B$.
\end{lemma}
\begin{proof}
Write $H_N=\sum_{b=1}^Nh_b$ with $h_b=L_b/\sqrt N$ as in~\cref{eq:hamiltonian}.
For each $j\ge2$, $L_b$ couples $\ket j\ket0_D$ to the $j-1$
orthogonal vectors $\ket i\ket{ij}_D$, $i<j$. It exchanges the central
vector and their normalized sum with coefficient $\sqrt{j-1}$ and
annihilates the orthogonal combinations. Distinct $j$ give orthogonal
blocks and $L_b$ vanishes on their complement, so
\begin{equation}\label{eq:single-site-norm}
 \|L_b\|=\max_{2\le j\le r}\sqrt{j-1}=\sqrt{r-1}=:a \qquad \textnormal{and} \qquad 
 \|h_b\|=a/\sqrt N \, .
\end{equation}
Let $U(t)=\ee^{-\ci tH_N}$ and $U_m(t)=(\prod_{b=1}^N\ee^{-\ci th_b/m})^m$.
The first-order product formula gives
\begin{align}\label{eq:abstract-product-formula}
 \|U(t)-U_m(t)\|
 \le\frac{t^2}{2m}\sum_{b<c}\|[h_b,h_c]\|
 \overset{\textnormal{\Cshref{eq:single-site-norm}}}{\le}\frac{a^2Nt^2}{2m}.
\end{align}
For two summands $A,B$, integrating
$\|\ee^{\ci uA} B\ee^{-\ci uA}-B\|\le u\|[A,B]\|$ up to $t/m$
bounds one product step by $(t/m)^2\|[A,B]\|/2$. Adding one summand
at a time and telescoping over the $m$ steps gives the first inequality.

First take $0\le t\le1$ and $m=N^2$. Purify an arbitrary joint state
$\gamma$ of the pairs, the bath and the local references by $Z$.
The two pulses $U(t)$ and $U_m(t)$ leave $B'Z$ untouched, so their
purifications have the same $B'Z$ marginal. To compare them, apply
\cref{eq:abstract-local-continuity} with all of $B^N$ as the touched
register. Then telescope over the $mN$ factors of $U_m(t)$. Each
factor touches only $B_b$ on Bob's side and changes the purification
by at most $\|\ee^{-\ci th_b/m}-\id\|\le a/(m\sqrt N)$ in vector norm.
For sufficiently large $N$ both distance bounds are at most one, giving
\begin{align}\label{ecost:thermal-interval}
 E(U(t)\gamma U(t)^\dagger)-E(\gamma)
 \overset{\textnormal{\Cshref{eq:abstract-local-continuity,eq:abstract-product-formula}}}{\le}
 \underbrace{f_{d_B^N}\!\left(\frac{a^2}{2N}\right)}_{O(1)}
 +\underbrace{mN f_{d_B}\!\left(\frac{a}{m\sqrt N}\right)}
             _{O(\sqrt N\log(N+1))}.
\end{align}
Here $\log(d_B^N)=N\log d_B$ in the first term, and
$h(u)=O(u\log(\mathrm e/u))$ as $u\downarrow0$ in the second.
A pulse of duration $t>0$ is a product of $\lceil t\rceil$ pulses of
duration at most one. Since~\cref{ecost:thermal-interval} allows a bath
already correlated with the pairs, the costs of these intervals add.

Now set $\gamma=\rho\otimes\tau$. Alice prepares the bath locally, so
$E(\gamma)=E(\rho)$. For an exponential pulse time $t$ of mean one,
$\mathbb E\lceil t\rceil=\sum_{j\ge0}\PP(t>j)=(1-\ee^{-1})^{-1}$.
Averaging the interval bound therefore gives
\begin{align}\label{ecost:thermal-step}
 E\big((\mathcal T_N\otimes\mathcal I_{A'B'})(\rho)\big)-E(\rho)
 \!\overset{\textnormal{convexity and local discard}}&{\le}\!
 \mathbb E_t\big[E(U(t)\gamma U(t)^\dagger)-E(\gamma)\big]\notag\\
 \!\overset{\textnormal{\Cshref{ecost:thermal-interval}}}&{\le}\!
 \mathbb E_t\lceil t\rceil\, O_{r,d_B}\!\left(\!\sqrt N\log(N\!+\!1)\!\right)
 \!=\!O_{r,d_B}\!\left(\!\sqrt N\log(N\!+\!1)\!\right).
\end{align}
\end{proof}

Write $\mathcal I=\mathcal I_{A'B'}$ and let $b_N:=C_{r,d_B}\sqrt N\log(N+1)$ be the upper bound from
\cref{lem_thermal_entanglement} on the entanglement increase in one
thermal collision.
Shuffling and discarding are LOCC,
and the channel in~\cref{eq:deorrelation} applies $\ell_n$ thermal collisions. Hence
\begin{align}\label{eq:abstract-total-error}
 E((\mathcal D_n^\sigma\otimes\mathcal I)(\eta))
 \overset{\textnormal{\Cshref{lem_thermal_entanglement}}}{\le}
 E((\mathcal A_n\otimes\mathcal I)(\eta))+\ell_n b_N
 \overset{\textnormal{\Cshref{lem_appending_entanglement}}}{\le}
 E(\eta)+n f_{d_B}(e_N)+k\log d_B+\ell_n b_N .
\end{align}
By~\cref{eq:parameters,eq_def_eN}, the two appending terms are
$O_\sigma(\sqrt n\log(n+1))$. Since $N\le2n$ and
$\ell_n=\lceil\log(n+1)\rceil$, the total increase is
$O_\sigma(\sqrt n\log^2(n+1))=o(n)$, uniformly over the input and the
dimensions of $A',B'$. This proves~\cref{eq:stability}. \qed
\subsection[Proof of the decorrelation property]{Proof of the decorrelation property (see~\cref{eq:decorrelation})}\label{sec:proof-decorrelation}
Appending and shuffling make the count nearly independent of the reference and give a system marginal close to $\sigma^{\otimes N}$, but quantum correlations with the reference can remain (as explained in~\cref{rem:why-thermal}). We then show that the thermal channel removes these remaining correlations.

\subsubsection{Appending and shuffling}\label{sec:decorrelation-counts}
Let $\zeta_{C^nR}$ satisfy $\zeta_{C^n}=\sigma^{\otimes n}$, and denote the
state after appending and shuffling by
\begin{align}\label{to:initial-state}
 \rho_0:=(\mathcal B_n\otimes\mathcal I_R)(\zeta)
 \qquad \textnormal{where} \qquad \mathcal B_n=\SYM_N\circ\mathcal A_n \, .
\end{align}

Put $p_* =\min_i p_i$ and $\delta=\PP(Y-X\notin\mathcal X_k)$ for
independent $X\sim\mu_n$ and $Y\sim\mu_N$. Let
$D_{s,x}=\Pi_{s,x}/\tr[\Pi_{s,x}]$.
All words of count $x$ have the same product probability, and $K_m$
acts as a scalar on that count subspace. Hence
\begin{equation}\label{to:padding-filter}
 \sigma^{\otimes n}=\sum_{x\in\mathcal X_n}\mu_n(x)D_{n,x}
 \qquad \textnormal{and} \qquad  K_mD_{n,x}K_m=\mu_N(x+m)D_{n,x}\, .
\end{equation}
Thus the input count $X$ and target count $Y$ can be sampled independently.
On the acceptance event $\mathsf A=\{Y-X\in\mathcal X_k\}$,
shuffling sends $D_{n,X}\otimes\psi_{Y-X}$ to $D_{N,Y}$,
since all basis words of total count $Y$ receive equal weight.
On rejection the output is $\chi_N$, which shuffling leaves unchanged.
Consequently,
\begin{align}
 \mathcal B_n(\sigma^{\otimes n})
 &=\mathbb E\bigl(\mathbf1_{\mathsf A}D_{N,Y}
                    +\mathbf1_{\mathsf A^c}\chi_N\bigr)
 \qquad \textnormal{and} \qquad 
 \sigma^{\otimes N}=\mathbb E(D_{N,Y})\, .
 \label{to:padding-calculation}
\end{align}
The two preparations agree whenever appending succeeds. Convexity of
trace distance therefore gives
\begin{align}
 \Delta(\mathcal B_n(\sigma^{\otimes n}),\sigma^{\otimes N})
 &\le\mathbb E\bigl(\mathbf1_{\mathsf A^c}
                        \Delta(\chi_N,D_{N,Y})\bigr)
 \le\PP(\mathsf A^c)=\delta\, .\label{to:padding-distance}
\end{align}
To bound rejection, put $Z=Y-X$. Its integer coordinates sum to $k$,
so rejection means that some $Z_i<0$. Independence of $X$ and $Y$ gives
$\mathbb E(Z_i)=kp_i$ and $\operatorname{Var}(Z_i)=(N+n)p_i(1-p_i)$.
Therefore
\begin{align}
 \delta
 =\PP(\exists i:\ Z_i<0)
 \overset{\textnormal{union bound}}&{\le}\sum_i\PP(Z_i<0)
 \overset{\mathbb E(Z_i)=kp_i>0}{\le} \sum_i\PP(|Z_i-kp_i|>kp_i)\notag\\
 \overset{\textnormal{Chebyshev}}&{\le} \sum_i\frac{(N+n)p_i(1-p_i)}{k^2p_i^2}
 \leq \frac{N+n}{k^2p_*^2}\sum_i p_i(1-p_i)
 \leq \frac{N+n}{k^2p_*^2}\, . \label{to:padding-rejection}
\end{align}
Combining \cref{to:padding-distance,to:padding-rejection} and using $N=n+k\le2n$ yields
\begin{equation}\label{to:padding-error}
 \Delta(\mathcal B_n(\sigma^{\otimes n}),\sigma^{\otimes N})
 =O(n/k^2)=O\!\left(\frac1{\ln^2(n+1)}\right)\, .
\end{equation}

\subsubsection{Thermal channel}\label{sec:decorrelation-thermal}
We first show that count independence survives the collisions. We then
show that a sufficiently long cold block makes the remaining correlations
small, and finally combine these cold blocks inside the thermal channel.
A collision is called cold when its bath is prepared in $\ket0$, and
thermal when it is prepared in $\tau$.
For $N$ pairs, with $H_N$ given by~\cref{eq:hamiltonian} at size $N$,
the cold channel at fixed time $t$ and its average are
\begin{equation}\label{eq:cold-channel}
 \mathcal C_{N,t}(V):=
 \tr_D[\ee^{-\ci tH_N}(V\otimes\proj{0}_D)\ee^{\ci tH_N}]
 \qquad \textnormal{and} \qquad 
 \mathcal C_N(V):=\int_0^\infty\ee^{-t}\mathcal C_{N,t}(V)\,\di t\, ,
\end{equation}
respectively.

Both channels commute with pair permutations and act trivially on $R$.
They therefore preserve the initial shuffling symmetry and the reference
marginal. The cold channel is used to analyze the thermal channel; the
decorrelation channel itself applies only thermal collisions.

\paragraph{Count independence survives the collisions.}
Quantum correlations with $R$ can remain after appending and shuffling and affect how the count
changes during these collisions. 
%
Let $q\ge0$ be an integer, and let $\mathcal K$ be any sequence of $q$ thermal or cold
collisions on $C^N$ and denote $\mathcal K=\mathcal V_q\circ\cdots\circ\mathcal V_1$ for $\mathcal V_j\in\{\mathcal T_N,\mathcal C_N\}$ with $\mathcal K=\mathcal I_{C^N}$ when $q=0$.
For a state $\zeta_{C^nR}$, write
\begin{align}\label{to:collision-output}
 \rho_{C^NR}:=\bigl((\mathcal K\circ\mathcal B_n)\otimes\mathcal I_R\bigr)(\zeta)
 \qquad \textnormal{and} \qquad 
 \rho_{R,y}:=\tr_{C^N}\!\left[(\Pi_{N,y}\otimes\id_R)\rho_{C^NR}\right].
\end{align}

\Needspace{10\baselineskip}
\begin{lemma}\label{lem:count-independence}
If $\zeta_{C^n}=\sigma^{\otimes n}$, then
\begin{equation}\label{to:count-bound}
 \frac12\sum_{y\in\mathcal X_N}
       \left\|\rho_{R,y}-\mu_N(y)\zeta_R\right\|_1
 \le\delta+C_\sigma q\left(\sqrt{\frac{k}{N}}+\frac1{\sqrt N}\right),
\end{equation}
where $\delta$ is the rejection probability from
\cref{to:padding-rejection} and $C_\sigma$ depends only on $\sigma$.
In particular, this is bounded uniformly for $q\le\ell_n$ by
\begin{equation}\label{to:uniform-count-error}
 \eta_n:=\delta+C_\sigma\ell_n
           \left(\sqrt{\frac{k}{N}}+\frac1{\sqrt N}\right)=o(1)\, .
\end{equation}
\end{lemma}
\begin{proof}
We may omit shuffling from this count calculation: the full collision
channel commutes with pair permutations, and the count projectors are
invariant under them. This does not change the count/reference coefficients.

Split the Hamiltonian in~\cref{eq:hamiltonian} according to which
pairs it acts on,
\begin{equation}\label{to:old-padding-split}
 H_N=\widehat H+H_{\rm pad},\qquad
 \widehat H:=\frac1{\sqrt N}\sum_{a=1}^nL_a
 \qquad \textnormal{and} \qquad H_{\rm pad}:=\frac1{\sqrt N}\sum_{a=n+1}^NL_a.
\end{equation}
The auxiliary Hamiltonian $\widehat H=\sqrt{n/N}\,H_n$ leaves the
appended pairs untouched. For any appended word $\ket{w_m}$ and any
vector $\ket v$ on the original pairs, bath, and references,
\begin{align}\label{to:padding-vector-bound}
 \|H_{\rm pad}(\ket v\otimes\ket{w_m})\|^2
 &=\frac1N\sum_{a=n+1}^N
       \|L_a(\ket v\otimes\ket{w_m})\|^2
 \overset{\textnormal{\Cshref{eq:single-site-norm}}}{\le}
 \frac{(r-1)k}{N}\|\ket v\|^2.
\end{align}
The cross terms vanish because each summand changes a different letter
of the appended word, producing orthogonal vectors. Put $C_r=\sqrt{r-1}$.
Since $\widehat H$ leaves this word unchanged, Duhamel's formula\footnote{This formula states $\ee^{-\ci tH_N}-\ee^{-\ci t\widehat H} = - \ci \int_0^t \ee^{-\ci (t-u) H_N} H_{\rm pad} \ee^{-\ci u \hat H} \di u$.} gives
\begin{align}\label{to:padding-pulse-error}
 \big\|(\ee^{-\ci tH_N}-\ee^{-\ci t\widehat H})
                  (\ket v\otimes\ket{w_m})\big\| 
\le\int_0^t
       \big\|H_{\rm pad}\ee^{-\ci u\widehat H}
                    (\ket v\otimes\ket{w_m})\big\|\,\di u
 \overset{\textnormal{\Cshref{to:padding-vector-bound}}}{\le}
 C_rt\sqrt{k/N}\,\|\ket v\|.
\end{align}
Purifying the input and bath, and then discarding the bath, gives the
same bound in trace distance. Replacing successive collisions with
their auxiliary versions adds these errors: use auxiliary collisions
before the collision being replaced, so its input still has the
unchanged appended word. Averaging each pulse time gives mean one.
Thus the error for $q$ collisions is at most $C_rq\sqrt{k/N}$.

Let $\widehat{\mathcal K}$ denote this auxiliary sequence on the original
pairs, using the same bath preparations and pulse-time distributions.
Apply the preceding estimate to every accepted appending outcome and
then measure the total count. If $\rho^{\rm acc}_{R,y}$ and
$\widehat\rho^{\rm acc}_{R,y}$ are the corresponding full and auxiliary
coefficients from these unshuffled accepted preparations, convexity
and the fact that the accepted probabilities
sum to $1-\delta\le1$ give
\begin{equation}\label{to:padding-dynamics-error}
 \frac12\sum_y
    \|\rho^{\rm acc}_{R,y}-\widehat\rho^{\rm acc}_{R,y}\|_1
 \le C_rq\sqrt{k/N}.
\end{equation}
We keep the rejected contribution separate; its total trace is $\delta$.

Give the bath labels charges $z_0=0$ and $z_{ij}=e_i-e_j$.
Each auxiliary collision conserves the system count minus the bath charge.
For a bath transition $u\to v$, put
$A_{vu}(t):={}_D\!\bra v\ee^{-\ci t\widehat H}\ket u_D$. This operator
shifts the system count by $z_v-z_u$,
\[
 A_{vu}(t)\Pi_{n,x}\overset{\textnormal{charge conservation}}{=}
 \Pi_{n,x+z_v-z_u}A_{vu}(t),
\]
where an invalid count projector is zero. Since $\|z_u\|_1\le2$,
the total count change $d$ after $q$ collisions satisfies
\begin{equation}\label{to:shift}
 \sum_i d_i=0 \qquad \textnormal{and} \qquad  \|d\|_1\le4q.
\end{equation}
Both bath preparations are diagonal in these labels. Tracing out the
baths gives a sum over transitions, each shifting ket and bra counts
by the same $d$. Measuring the final count therefore removes terms with
different initial counts. We may compute the measured output from the
blocks $\zeta_x=(\Pi_{n,x}\otimes\id_R)\zeta(\Pi_{n,x}\otimes\id_R)$.

For $x\in\mathcal X_n$ and a count change $d$ satisfying \cref{to:shift},
let the corresponding reference coefficient be
\begin{equation}\label{to:old-reference-coefficients}
 G_{x,d}:=\tr_{C^n}\!\left[
    (\Pi_{n,x+d}\otimes\id_R)
    (\widehat{\mathcal K}\otimes\mathcal I_R)(\zeta_x)\right].
\end{equation}
The count projector can equivalently be inserted on both sides before
taking the partial trace, so these coefficients are positive. Trace preservation gives
\begin{equation}\label{to:path-mass}
 G_{x,d}\ge0,\qquad
 \sum_dG_{x,d}=\tr_{C^n}\zeta_x \qquad \textnormal{and} \qquad 
 \sum_d\tr[G_{x,d}]=\mu_n(x)\, .
\end{equation}
These coefficients do not depend on the freshly drawn count $Y$.
Indeed, $K_m\zeta_xK_m=\mu_N(x+m)\zeta_x$, so at fixed $x$ the
filter changes only the weight, and the auxiliary collisions act only
on the original pairs. On acceptance,
the appended word has count $Y-x$, and the original pairs end with
count $x+d$. Their total count is therefore $Y+d$, giving
\begin{equation}\label{to:path-formula}
 \widehat\rho^{\rm acc}_{R,y}
 =\sum_{x,d:\,y-d-x\in\mathcal X_k}
        \mu_N(y-d)G_{x,d}.
\end{equation}

Compare these coefficients with
\begin{equation}\label{to:count-comparison}
 \widetilde\rho_{R,y}:=\sum_{x,d}\mu_N(y-d)G_{x,d},
 \qquad \textnormal{for} \qquad  y\in\mathcal X_N.
\end{equation}
Removing the acceptance restriction adds positive terms. Their total
trace is at most
\begin{align}\label{to:count-deficit}
 \sum_y\tr[\widetilde\rho_{R,y}-\widehat\rho^{\rm acc}_{R,y}]
 \le\sum_{x,d}\tr[G_{x,d}]
          \sum_{Y:\,Y-x\notin\mathcal X_k}\mu_N(Y) 
 \overset{\textnormal{\Cshref{to:path-mass}}}{=}
    \sum_x\mu_n(x)\PP(Y-x\notin\mathcal X_k)=\delta.
\end{align}
The actual rejected coefficients are also positive with total trace
$\delta$. Together with \cref{to:padding-dynamics-error}, the triangle
inequality therefore gives
\begin{equation}\label{to:comparison-error}
 \frac12\sum_y\|\rho_{R,y}-\widetilde\rho_{R,y}\|_1
 \le C_rq\sqrt{k/N}+\delta.
\end{equation}
The comparison coefficients need not sum to a normalized state; the
preceding trace bound is all that is needed.

Finally, $\sum_{x,d}G_{x,d}=\zeta_R$. Positivity of the coefficients
and the count-translation bound give
\begin{align}
 \frac12\sum_y\|\widetilde\rho_{R,y}-\mu_N(y)\zeta_R\|_1
 \le\frac12\sum_{x,d}\tr[G_{x,d}]
             \sum_y|\mu_N(y-d)-\mu_N(y)| 
 \overset{\textnormal{\Cshref{lem_count_translation,to:shift}}}{\le}
       \frac{C_\sigma q}{\sqrt N}.
 \label{to:count-error-sum}
\end{align}
Here the inner sum can be extended to the whole lattice, with $\mu_N$
zero outside $\mathcal X_N$, and $\sum_{x,d}\tr[G_{x,d}]=1$.
Combining \cref{to:comparison-error,to:count-error-sum} proves
\cref{to:count-bound}. The choices in \cref{eq:parameters} and the
rejection bound \cref{to:padding-rejection} give
$\delta=o(1)$ and $\ell_n\sqrt{k/N}=o(1)$, proving
\cref{to:uniform-count-error}.
\end{proof}

\paragraph{A cold block makes the remaining correlations small.}
We now use the symmetry from shuffling and the count estimate to control
all correlations with $R$. Cold collisions first bring the system close
to a subspace they leave unchanged. On that subspace, shuffling leaves
only the count correlations, which are already small.

For $N$ pairs define the collective operators
\begin{equation}\label{eq:collective}
 E_{ij}^{(N)}=\sum_{a=1}^N\ket i\bra j_{C_a},\quad
 F_i^{(N)}=E_{ii}^{(N)},\quad R_{ij}^{(N)}=N^{-1/2}E_{ij}^{(N)},\quad \textnormal{and} \quad
 Q_N=\sum_{i<j}(R_{ij}^{(N)})^\dagger R_{ij}^{(N)}.
\end{equation}
Using~\cref{eq:hamiltonian} with $N$ pairs we have $H_N=\sum_{i<j}(R_{ij}^{(N)}\otimes\ket{ij}\bra0
+(R_{ij}^{(N)})^\dagger\otimes\ket0\bra{ij})$.

Let $P=P_N$ be the projector with
\begin{equation}\label{eq:cold-projector}
 \operatorname{ran}P=\ker Q_N=\bigcap_{i<j}\ker E_{ij}^{(N)},
\end{equation}
since $\bra\psi Q_N\ket\psi=N^{-1}\sum_{i<j}\|E_{ij}^{(N)}\ket\psi\|^2$.

For a vector $v$ in this subspace, $H_N(v\otimes\ket0_D)=0$, so every
cold collision leaves it unchanged. We call this the stationary subspace.
The collective commutators also give $[F_i^{(N)},Q_N]=0$, so $P_N$
commutes with the count projectors.

\begin{example}[Cooling need not produce a unique final state] \label{ex_cooling}
Take two two-level systems and write
\begin{align}
 \ket{\varphi_{\textnormal{sym}}}:=\frac{\ket{12}+\ket{21}}{\sqrt2}
 \qquad \textnormal{and} \qquad 
 \ket{\varphi_{\textnormal{asym}}}:=\frac{\ket{12}-\ket{21}}{\sqrt2} \, .
\end{align}
Since $R_{12}^{(2)}\ket{\varphi_{\textnormal{sym}}}=\ket{11}$, a cold collision gives
\begin{align}
 \mathcal C_2(\proj{\varphi_{\textnormal{sym}}})
 =\tfrac35\proj{\varphi_{\textnormal{sym}}}+\tfrac25\proj{11}.
\end{align}
Here $2/5=\int_0^\infty\ee^{-t}\sin^2t\,\di t$ is the probability
of reaching $\ket{11}$ in one collision. Once reached, $\ket{11}$ stays
unchanged under further cold collisions. Hence
\begin{align}
 \mathcal C_2^J(\proj{\varphi_{\textnormal{sym}}})
 =\left(\tfrac35\right)^J\proj{\varphi_{\textnormal{sym}}} +\left(1-\left(\tfrac35\right)^J\right)\proj{11}
 \xrightarrow{J\to\infty}\proj{11}.
\end{align}
Starting from $\ket{\varphi_{\textnormal{asym}}}$ instead gives
$\mathcal C_2^J(\proj{\varphi_{\textnormal{asym}}})=\proj{\varphi_{\textnormal{asym}}}$ for every $J$: the two transitions
to $\ket{11}$ cancel because of the minus sign.
The two limiting vectors span the stationary subspace. After shuffling,
only their counts $(2,0)$ and $(1,1)$ can carry correlations with $R$
(\cref{lem:kernel}).
\end{example}
The next lemma bounds
the weight remaining outside the corresponding subspace for
$\sigma^{\otimes N}$.
\begin{lemma}\label{el:cooling-lemma}
Let $P$ be defined by \cref{eq:cold-projector} and put
$g=\min_{i<r}(p_i-p_{i+1})>0$. There exists a constant $C_{\sigma}$ such that for any integer $J$ with $1\le J\le gN/8$
\begin{equation}\label{el:cooling-bound}
 \tr\bigl[(\id-P)\mathcal C_N^{J}
                  (\sigma^{\otimes N})\bigr]
 \le \frac{C_\sigma}{J}+\frac{C_\sigma}{N} \, .
\end{equation}
\end{lemma}
\begin{proof}
Write $Q=Q_N$, $R_{ij}=R_{ij}^{(N)}$, $F_i=E_{ii}^{(N)}$, $d_{ij}=(F_i-F_j+j-i+1)/N$ and recall the matrix-unit commutators
\begin{align} \label{eq_matrix_unit_comm}
[E_{ij},E_{ab}]=\delta_{ja}E_{ib}-\delta_{bi}E_{aj} \, .
\end{align}
For $i<j$, expand $NQ=\sum_{u<v}E_{vu}E_{uv}$.
Using $[AB,C]=A[B,C]+[A,C]B$ yields
\begin{align}
 [NQ,E_{ij}]
&= \sum_{u<v}\bigl(E_{vu}[E_{uv},E_{ij}] +[E_{vu},E_{ij}]E_{uv}\bigr)\notag\\
 \overset{\textnormal{\Cshref{eq_matrix_unit_comm}}}&{=} \sum_{u<i}E_{iu}E_{uj}-\sum_{v>j}E_{vj}E_{iv} +\sum_{v>i}E_{vj}E_{iv}-\sum_{u<j}E_{iu}E_{uj}\notag\\
&= \sum_{u=i+1}^{j}E_{uj}E_{iu} -\sum_{u=i}^{j-1}E_{iu}E_{uj}\notag\\
&= (F_j-F_i)E_{ij}+\sum_{u=i+1}^{j-1}[E_{uj},E_{iu}]\notag\\
&= (F_j-F_i)E_{ij}-(j-i-1)E_{ij}\notag\\
&= -E_{ij}(F_i-F_j+j-i+1)\, . \label{eq_long_comm_calc}
\end{align}
Dividing \cref{eq_long_comm_calc} by $N\sqrt N$ and using
$R_{ij}=E_{ij}/\sqrt N$ gives $[Q,R_{ij}]=-R_{ij}d_{ij}$, or
\begin{equation}\label{el:Q-commutator}
 QR_{ij}=R_{ij}(Q-d_{ij}) \, .
\end{equation}
The product state $\sigma^{\otimes N}$ is scalar on every count
subspace, and $Q$ preserves counts. We can therefore write it as a
mixture of simultaneous eigenvectors of $Q$ and the counts.
For the analysis, measure each bath in its defining basis before
discarding it. Averaging the resulting branches gives the same channel
$\mathcal C_N$.

Suppose a normalized vector $v$ has count $x$ and $Q$-eigenvalue
$\lambda>0$. The vector
\begin{align}
 u:=\frac1{\sqrt\lambda}\sum_{i<j}R_{ij}v\otimes\ket{ij}_D
\end{align}
is normalized, since $\sum_{i<j}R_{ij}^\dagger R_{ij}=Q$.
Moreover, $H_N(v\otimes\ket0_D)=\sqrt\lambda\,u$ and
$H_Nu=\sqrt\lambda\,v\otimes\ket0_D$. Thus the evolution is the
same two-dimensional rotation as in \cref{ex:thermal-three-pairs}:
\begin{align}
 \ee^{-\ci tH_N}(v\otimes\ket0_D)
 =\cos(t\sqrt\lambda)\,v\otimes\ket0_D
   -\ci\sin(t\sqrt\lambda)\,u.
\end{align}
Bath outcome $0$ leaves $v$ unchanged. Outcome $ij$ gives the
normalized vector proportional to $R_{ij}v$, whose count is
$x+e_i-e_j$. By \cref{el:Q-commutator}, its $Q$-eigenvalue is
$\lambda-d_{ij}(x)$, where $d_{ij}(x)=(x_i-x_j+j-i+1)/N$.
The normalized outcome vectors are independent of $t$, so averaging
over the pulse time changes only their probabilities.
The total probability of a nonzero bath outcome, averaged over $t$, is
\begin{align}
 \int_0^\infty\ee^{-t}\sin^2(t\sqrt\lambda)\,\di t
 =\frac{2\lambda}{1+4\lambda}.
\end{align}
When $\lambda=0$, every $R_{ij}v$ vanishes and the state stays unchanged.
Thus every recorded branch remains a simultaneous eigenvector of $Q$
and the counts.

Denote the initial count by $Z$, and let
$\mathsf G=\{\|Z-Np\|_\infty\le gN/8\}$. Each collision changes each count
coordinate by at most one. On $\mathsf G$, throughout the first
$J\le gN/8$ collisions we therefore have
$x_i-x_j\ge3gN/4-2J\ge gN/2$, so $d_{ij}(x)\ge\gamma:=g/2$.
Whenever $\lambda>0$, some $R_{ij}v$ is nonzero, and positivity of
$Q$ gives $\lambda-d_{ij}(x)\ge0$. Hence $\lambda\ge\gamma$.
A nonzero bath outcome lowers $\lambda$ by at least $\gamma$, and
occurs with probability at least $2\gamma/(1+4\gamma)$. The conditional expected
decrease, given any preceding trajectory on $\mathsf G$ with
$\lambda>0$, is consequently at least
$\kappa:=2\gamma^2/(1+4\gamma)$.

Write $\lambda_j$ for the $Q$-eigenvalue after $j$ collisions.
Once it reaches zero it stays there, so
\begin{align}
 \kappa J\,\PP(\lambda_J>0,\mathsf G)
 &\le\kappa\sum_{j=0}^{J-1}\PP(\lambda_j>0,\mathsf G)
 \overset{\textnormal{conditional decrease}}{\le}\sum_{j=0}^{J-1}
       \mathbb E\bigl((\lambda_j-\lambda_{j+1})\mathbf1_{\mathsf G}\bigr)\notag\\
 \overset{\textnormal{telescoping and }\lambda_J\ge0}&{\le}\mathbb E(\lambda_0)
 =\tr[Q\sigma^{\otimes N}]
 =\sum_{i<j}p_j.\label{el:cooling-telescoping}
\end{align}
The last identity follows by expanding the collective sums: distinct-site
terms vanish because $\tr[\sigma\ket i\bra j]=0$ for $i\ne j$.
The initial count $Z$ has law $\mu_N$. Each $Z_i$ is a sum of $N$
independent Bernoulli variables with success probability $p_i$, so
$\mathbb E(Z_i)=Np_i$ and $\operatorname{Var}(Z_i)=Np_i(1-p_i)$.
Consequently,
\begin{align}
 \PP(\mathsf G^c)
 &=\PP\left(\max_i|Z_i-Np_i|>\frac{gN}{8}\right)
 \overset{\textnormal{union bound}}{\le}
 \sum_i\PP\left(|Z_i-Np_i|>\frac{gN}{8}\right)\notag\\
 \overset{\textnormal{Chebyshev}}&{\le}
 \sum_i\frac{\operatorname{Var}(Z_i)}{(gN/8)^2}
 =\frac{64}{g^2N}\sum_i p_i(1-p_i)
 \le\frac{64}{g^2N}.\label{el:count-tail}
\end{align}
Each recorded branch lies in $P$ exactly when its $Q$-eigenvalue is zero.
The outside-kernel weight is therefore $\PP(\lambda_J>0)$, and
\begin{align}
 \tr[(\id-P)\mathcal C_N^J(\sigma^{\otimes N})]
 \le\PP(\lambda_J>0,\mathsf G)+\PP(\mathsf G^c)
 \overset{\textnormal{\Cshref{el:cooling-telescoping,el:count-tail}}}{\le}
 \frac{\sum_{i<j}p_j}{\kappa J}+\frac{64}{g^2N},
\end{align}
which proves the lemma.
\end{proof}


The state is already shuffled, and every collision preserves this symmetry. On the stationary
subspace, this leaves only correlations carried by the count, as
illustrated by~\cref{ex:kernel-two-copies}.
\begin{example}\label{ex:kernel-two-copies}
For two two-level systems, cold collisions (with bath state $\proj0$)
leave both $\ket{11}$ and $\ket{\varphi_{\textnormal{asym}}}:=(\ket{12}-\ket{21})/\sqrt2$ unchanged.
The entangled state $\ket\phi=(\ket{11}\ket0_R+\ket{\varphi_{\textnormal{asym}}}\ket1_R)/\sqrt2$
is also unchanged, so cooling alone preserves its correlations with $R$.
Shuffling gives
\begin{align}
 (\SYM_2\otimes\mathcal I_R)(\proj\phi)
 =\tfrac12\proj{11}\otimes\proj0_R
       +\tfrac12\proj{\varphi_{\textnormal{asym}}}\otimes\proj1_R.
\end{align}
Swapping the copies fixes $\ket{11}$ and negates $\ket{\varphi_{\textnormal{asym}}}$,
so averaging cancels the cross terms.
The shuffled state is still correlated with $R$: count $(2,0)$ corresponds
to $\ket{11}\ket0_R$, while count $(1,1)$ corresponds to
$\ket{\varphi_{\textnormal{asym}}}\ket1_R$.
The count therefore perfectly distinguishes the two reference states.
Conditional on either count, however, the system and reference are independent.
Thus, on this subspace, once the count is nearly independent of the reference, shuffling makes the entire system nearly independent of the reference.
\end{example}
\Cref{lem:kernel} extends this observation to arbitrary numbers of copies and levels. 
Since $P_N$ commutes with the count projectors, $P_{N,x}=P_N\Pi_{N,x}$ is a projector. For every count $x$, put
\begin{equation}\label{eq:kernel-states}
 \Omega_{N,x}=\begin{cases}
 P_{N,x}/\tr[P_{N,x}],&P_{N,x}\ne0,\\
 \chi_N,&P_{N,x}=0,
 \end{cases}
 \qquad \textnormal{and} \qquad \overline\Omega_N=\sum_x\mu_N(x)\Omega_{N,x}.
\end{equation}
Here $\chi_N=\xi_A^{\otimes N}\otimes\xi_B^{\otimes N}$ is the fallback
product state on $N$ pairs. Every $\Omega_{N,x}$ is normalized, including
at absent kernel blocks, so $\overline\Omega_N$ is a state.
For states supported on $P_N$, the subspace left
unchanged by cold collisions, shuffling has a simple consequence: once the count $x$ is specified, the system is in the fixed state $\Omega_{N,x}$, independently of the reference. Thus all remaining correlations with $R$ are carried by the count.
\Needspace{8\baselineskip}
\begin{lemma}\label{lem:kernel}
For every positive $V$ supported on $P_N\otimes\id_R$,
\begin{equation}\label{eq:kernel-twirl}
 (\SYM_N\otimes\mathcal I_R)(V)
 =\sum_x\Omega_{N,x}\otimes
       \tr_{C^N}[(P_{N,x}\otimes\id_R)V].
\end{equation}
\end{lemma}
\begin{proof}
We first show that every permutation-invariant operator becomes scalar
on each count block when restricted to the cold kernel.
Write $E_{ij}=E_{ij}^{(N)}$ and $P_x=P_{N,x}$. For $i<j$ and
$z\in\mathbb C$,
\begin{equation}\label{eq:kernel-shear}
 (\id+z\ket i\bra j)^{\otimes N}P_N
= \ee^{zE_{ij}}P_N
 \overset{E_{ij}P_N=0}{=}P_N.
\end{equation}
Every upper triangular matrix $T$ with diagonal entries one is a
product of these elementary matrices (Gaussian elimination).
Applying \cref{eq:kernel-shear} to each factor gives 
\begin{align} \label{eq_dsdsds}
T^{\otimes N}P_N=P_N \, .
\end{align}

For $A>0$, Cholesky factorization, with the diagonal separated, gives
$A=T^\dagger\Lambda T$, where $T$ is as above and
$\Lambda=\sum_i\lambda_i\proj i$ with $\lambda_i>0$. Hence
\begin{align}
 P_NA^{\otimes N}P_N
= P_N(T^\dagger)^{\otimes N}\Lambda^{\otimes N}T^{\otimes N}P_N
 \overset{\textnormal{\Cshref{eq_dsdsds}}}&{=} P_N\Lambda^{\otimes N}P_N
 \overset{\textnormal{definition of the counts}}{=}
 \sum_x\left(\prod_i\lambda_i^{x_i}\right)P_x.
 \label{eq:kernel-tensor-power}
\end{align}
Every single-pair matrix is a complex linear combination of
positive definite matrices (split into Hermitian parts and shift by
multiples of $\id$). Their tensor products therefore span all operators.
For $A_1,\ldots,A_N>0$, we have\footnote{For $N=2$, this reads $ \SYM_2(A_1\otimes A_2) = \frac{1}{2} (A_1 \otimes A_2 + A_2 \otimes A_1) = \frac{1}{2} ((A_1 + A_2)^{\otimes 2} - A_1^{\otimes 2} - A_2^{\otimes 2})$.}
\begin{equation}\label{eq:tensor-polarization}
 \SYM_N(A_1\otimes\cdots\otimes A_N)
=
 \frac1{N!}\sum_{S\subseteq\{1,\ldots,N\}}(-1)^{N-|S|}
 \left(\sum_{a\in S}A_a\right)^{\otimes N} \, .
\end{equation}
The empty-subset term vanishes, and every other subset sum is positive
definite. For $O=\SYM_N(O)$, the preceding spanning argument therefore gives
\begin{equation}\label{eq:invariant-tensor-expansion}
 O\overset{\textnormal{\Cshref{eq:tensor-polarization}}}{=}
 \sum_\alpha b_\alpha A_\alpha^{\otimes N},
 \qquad \textnormal{for} \qquad  b_\alpha\in\mathbb C \qquad \textnormal{and} \qquad A_\alpha>0 \, .
\end{equation}
Together, \cref{eq:kernel-tensor-power,eq:invariant-tensor-expansion}
show that $P_NOP_N$ is a linear combination of the mutually orthogonal
$P_x$: it is scalar on each count block.

First take $R$ to be trivial and let $V=P_NVP_N$ be any operator.
Since $P_N$ commutes with permutations, $Y=\SYM_N(V)$ is still
supported on $P_N$ and is permutation invariant. Thus $Y=\sum_x c_xP_x$.
Each $P_x$ also commutes with permutations, so
\begin{align}
 c_x\tr[P_x]=\tr[P_xY]=\tr[P_xV] \, .
\end{align}
Consequently,
\begin{equation}\label{eq:kernel-compression}
 \SYM_N(V)=\sum_{x:P_x\ne0}\frac{P_x}{\tr[P_x]}\tr[P_xV] \, .
\end{equation}
For a general reference, write
$V=\sum_{a,b}V_{ab}\otimes\ket a\bra b_R$ in an orthonormal basis of $R$.
Each $V_{ab}$ is supported on $P_N$, so \cref{eq:kernel-compression}
applies to it. Reassembling these matrix entries replaces $\tr[P_xV]$
by $\sum_{a,b}\tr[P_xV_{ab}]\ket a\bra b_R
=\tr_{C^N}[(P_x\otimes\id_R)V]$, proving \cref{eq:kernel-twirl}.
\end{proof}


The preceding lemmas now apply to a cold block after any allowed number
of thermal collisions. The product-marginal estimate is what lets us
apply the cooling bound to these intermediate states.
For sufficiently large $n$, take any integer block length
$1\le J\le\min\{\ell_n,gN/8\}$ as in~\cref{el:cooling-lemma}. For integers $j\ge0$
with $jJ\le\ell_n$, let $\rho_j$ be the state after $jJ$ thermal collisions,
averaged over all bath labels and pulse times, and put
\begin{align}
 \rho_j:=\bigl((\mathcal T_N^{jJ}\circ\mathcal B_n)
                 \otimes\mathcal I_R\bigr)(\zeta)
 \qquad \textnormal{and} \qquad
 d_j:=\Delta(\rho_j,(\rho_j)_{C^N}\otimes\zeta_R).
 \label{to:block-states}
\end{align}
Stationarity and contractivity~\cite[Exercise 9.1.8]{wilde_book} give, for every $j$,
\begin{equation}\label{to:block-marginal}
 \Delta((\rho_j)_{C^N},\sigma^{\otimes N})
 \le\Delta(\mathcal B_n(\sigma^{\otimes n}),\sigma^{\otimes N})
 \overset{\textnormal{\Cshref{to:padding-distance}}}{\le}\delta.
\end{equation}
For $(j+1)J\le\ell_n$, consider the output of a cold block applied to $\rho_j$:
\begin{equation}\label{to:cold-branch-state}
 \omega_j:=(\mathcal C_N^J\otimes\mathcal I_R)(\rho_j).
\end{equation}
All collisions commute with pair permutations and preserve the reference
marginal. Thus $\omega_j$ is permutation invariant and
$(\omega_j)_R=\zeta_R$.
Put
\[
 \varepsilon_{\mathrm{cold}}
 :=\tr[(\id-P_N)\mathcal C_N^J(\sigma^{\otimes N})]
 \overset{\textnormal{\Cshref{el:cooling-bound}}}{\le}
 C_\sigma(J^{-1}+N^{-1}),
\]
where the bound holds throughout this range of $J$. Applying
$\mathcal C_N^J$ to both states in \cref{to:block-marginal} preserves
their distance bound. Since the probability of an effect changes by
at most the trace distance, we obtain
\begin{equation}\label{to:cold-leakage}
 \varepsilon_j:=\tr[(\id-P_N)(\omega_j)_{C^N}]
 \le\varepsilon_{\mathrm{cold}}+\delta.
\end{equation}

The state $\omega_j$ results from $jJ$ thermal collisions followed by
$J$ cold collisions. Hence \cref{lem:count-independence}, with
$q=(j+1)J\le\ell_n$, gives
\begin{equation}\label{to:cold-branch-counts}
 \frac12\sum_{y\in\mathcal X_N}
 \left\|\tr_{C^N}\!\left[(\Pi_{N,y}\otimes\id_R)\omega_j\right]
                 -\mu_N(y)\zeta_R\right\|_1\le\eta_n,
\end{equation}
uniformly in $j$, where $\eta_n=o(1)$ is defined in
\cref{to:uniform-count-error}.
To use this count estimate, compare $\omega_j$ with the state obtained
by measuring its count and preparing the fixed state $\Omega_{N,y}$:
\begin{equation}\label{to:count-reconstructed-state}
 \widetilde\omega_j:=\sum_y\Omega_{N,y}\otimes
       \tr_{C^N}[(\Pi_{N,y}\otimes\id_R)\omega_j].
\end{equation}
This measure-and-prepare channel fixes
$(P_N\otimes\id_R)\omega_j(P_N\otimes\id_R)$ by permutation
invariance and \cref{eq:kernel-twirl}. Thus it can change $\omega_j$
only through its distance from this projected state. Abbreviating
$P_N\otimes\id_R$ by $P$, the triangle inequality, contractivity~\cite[Exercise 9.1.8]{wilde_book},
and gentle projection give
\begin{align}
 \Delta(\omega_j,\widetilde\omega_j)
 &\le2\Delta(\omega_j,P\omega_jP)
 \le2\sqrt{\varepsilon_j}.\label{to:kernel-reconstruction}
\end{align}
Preparing the states $\Omega_{N,y}$ also contracts the count distance
in \cref{to:cold-branch-counts}, so
\begin{align}
 \Delta(\widetilde\omega_j,\overline\Omega_N\otimes\zeta_R)
 \le\eta_n, \quad 
 \Delta(\omega_j,\overline\Omega_N\otimes\zeta_R)
 \le2\sqrt{\varepsilon_j}+\eta_n, \quad 
 \Delta(\omega_j,(\omega_j)_{C^N}\otimes\zeta_R)
 \le4\sqrt{\varepsilon_j}+2\eta_n.
 \label{to:branch-decoupling}
\end{align}
The last inequality follows by taking the partial trace in the middle
inequality and applying the triangle inequality. Together with
\cref{to:cold-leakage}, this gives the uniform bound
\begin{equation}\label{to:cold-decoupling}
 \Delta(\omega_j,(\omega_j)_{C^N}\otimes\zeta_R)
 \le e_n \qquad \textnormal{and} \qquad 
 e_n:=4\sqrt{\varepsilon_{\mathrm{cold}}+\delta}+2\eta_n.
\end{equation}

\paragraph{Repeated thermal blocks yield decorrelation.}
The previous subsection bounds the correlations after a cold block.
We now use the positive probability of such a block in the thermal
channel to make the full output nearly independent of $R$.
Put $M:=\lfloor\ell_n/J\rfloor\ge1$. Divide the first $JM$ thermal collisions into $M$
consecutive, nonoverlapping blocks of $J$.
A block is called cold if all its prepared bath labels are zero; it applies
$\mathcal C_N^J$ and has probability $c^{-J}\in(0,1)$.
Let $\mathcal F$ be the channel conditioned on at least one prepared bath label
in the block being nonzero. This conditioning concerns only the
independently prepared baths, so $\mathcal F$ is a convex combination
of collision sequences and hence completely positive and trace preserving.
Thus
\begin{equation}\label{to:block-mixture}
 \mathcal T_N^J=c^{-J}\mathcal C_N^J+(1-c^{-J})\mathcal F.
\end{equation}
We now use the states $\rho_j,\omega_j$ and distances $d_j$ from the
previous subsection for $0\le j\le M$ (and $j<M$ for $\omega_j$).

By \cref{to:block-mixture},
$\rho_{j+1}=c^{-J}\omega_j+(1-c^{-J})(\mathcal F\otimes\mathcal I_R)(\rho_j)$.
Both terms have reference marginal $\zeta_R$, so their system marginals tensored with $\zeta_R$ form the same mixture. Convexity of trace distance therefore bounds $d_{j+1}$ by the weighted sum of their correlation distances. The cold term is at most $e_n$ by \cref{to:cold-decoupling} and the other term is at most $d_j$ by contractivity under $\mathcal F\otimes\mathcal I_R$. Thus
\begin{equation}\label{to:block-recurrence}
 d_{j+1}\le c^{-J}e_n+(1-c^{-J})d_j.
\end{equation}
Iterating this inequality and using $d_0\le1$ gives
\begin{align}
 d_M
 \le(1-c^{-J})^M d_0+\bigl(1-(1-c^{-J})^M\bigr)e_n
 \le(1-c^{-J})^M+e_n.
 \label{to:iterated-recurrence}
\end{align}

\Needspace{8\baselineskip}
\begin{example}[Why repeated thermal blocks suffice]
Take $\tau=\frac45\proj0+\frac15\proj{12}$ and $J=2$.
A block of two collisions is cold with probability $c^{-J}=(4/5)^2=16/25$.
If $e_n$ bounds the correlation distance after the cold part of each
block, \cref{to:block-recurrence} reads
\begin{align}
 d_{j+1}\le\tfrac{16}{25}e_n+\tfrac9{25}d_j,
 \qquad
 d_2\le\left(\tfrac9{25}\right)^2d_0
       +\left(1-\left(\tfrac9{25}\right)^2\right)e_n.
\end{align}
The coefficient of $d_0$ is the probability that neither block is cold.
With $M$ blocks it becomes $(9/25)^M$, while the remaining contribution
is controlled by $e_n$. This illustrates the role of $M$; making the
cold-block error small also requires choosing $J$ and $n$ sufficiently large.
\end{example}

Let $\Omega:=\rho_M$ be the state after the $M=\lfloor\ell_n/J\rfloor$
complete blocks of thermal collisions, each containing $J$ collisions.
Combining \cref{to:block-marginal,to:iterated-recurrence}
with the triangle inequality yields
\begin{align}
 \Delta(\Omega,\sigma^{\otimes N}\otimes\zeta_R)
 \le d_M+\delta 
 \le4\sqrt{\varepsilon_{\mathrm{cold}}+\delta}
       +2\eta_n+(1-c^{-J})^M+\delta \, .
 \label{to:final-bound}
\end{align}
Since $JM\le\ell_n$, the remaining collisions and final partial trace
give the channel in \cref{eq:deorrelation}:
\begin{equation}\label{to:completed-output}
 (\mathcal D_n^\sigma\otimes\mathcal I_R)(\zeta)
 =\tr_{n+1,\ldots,N}\!\left[
    (\mathcal T_N^{\ell_n-JM}\otimes\mathcal I_R)(\Omega)\right].
\end{equation}
By \cref{eq_stationary}, these remaining collisions and the partial trace
send $\sigma^{\otimes N}\otimes\zeta_R$ to
$\sigma^{\otimes n}\otimes\zeta_R$. Thus \cref{to:completed-output} yields
\begin{equation}\label{to:completed-output-bound}
 \Delta\bigl((\mathcal D_n^\sigma\otimes\mathcal I_R)(\zeta),
               \sigma^{\otimes n}\otimes\zeta_R\bigr)
 \overset{\textnormal{contractivity}}{\le}
 \Delta(\Omega,\sigma^{\otimes N}\otimes\zeta_R).
\end{equation}

We may choose the block length in the proof because the channel itself
is independent of $J$. Take $J=\lfloor\ln\ell_n/(2\ln c)\rfloor$ for
sufficiently large $n$. This grows proportionally to $\ln\ell_n$ and
satisfies $1\le J\le\min\{\ell_n,gN/8\}$. Each block is cold with
probability $c^{-J}\ge1/\sqrt{\ell_n}$, so the probability of missing
every cold block satisfies
\[
 (1-c^{-J})^M\overset{1-u\le\ee^{-u}}{\le}\ee^{-M c^{-J}}
 \overset{M\ge\ell_n/(2J)}{\le}\exp\!\left(-\frac{\sqrt{\ell_n}}{2J}\right).
\]
By~\cref{eq:parameters,to:padding-rejection,to:uniform-count-error},
$\delta\le\eta_n=O_\sigma((\ln n)^{-2}+n^{-1/4}(\ln n)^{3/2})$.
Since $\varepsilon_{\mathrm{cold}}\le C_\sigma(J^{-1}+N^{-1})$, every
term in~\cref{to:final-bound} is $O_\sigma(1/\sqrt J)$. Thus
\begin{align}
 \sup_{R\textnormal{ finite},\ \zeta: \zeta_{C^n}=\sigma^{\otimes n}}
 \Delta\bigl((\mathcal D_n^\sigma\otimes\mathcal I_R)(\zeta),
                         \sigma^{\otimes n}\otimes\zeta_R\bigr)
 \overset{\textnormal{\Cshref{to:completed-output-bound,to:final-bound}}}{=}
 O_\sigma\!\left(\frac1{\sqrt{\ln\ln n}}\right),
 \label{to:cooling-limit}
\end{align}
which proves~\cref{eq:decorrelation}. \qed

\begin{example}\label{ex:thermal-majority}
As explained in~\cref{rem:why-thermal}, only the $\ket2$ amplitude changes sign.
Flipping all signs gives a common phase $(-1)^m$ to strings with $m$ copies of $\ket2$,
so only interference between counts can reveal $B$.

\smallskip
A cold bath can take up an excitation from any pair through the transition
$\ket2\to\ket1$. The amplitudes from the different pairs add. A long cold block
brings the shuffled pairs close to the subspace where this total amplitude vanishes.
There, reading the eigenbasis count $x$ and preparing $\Omega_{N,x}$ reproduces
the shuffled state (\cref{lem:kernel}). For either majority, the count law stays
close to $\mu_N$ through the collisions (\cref{to:cold-branch-counts}).
Thus both cold outputs are close to the same mixture $\sum_x\mu_N(x)\Omega_{N,x}$.

\smallskip
Each bath is cold with probability $4/5$. The probability that none of the chosen
blocks is entirely cold tends to zero, and later collisions cannot make the signs
easier to distinguish (\cref{to:iterated-recurrence}). Thus the two conditional
outputs $\rho_b^{\rm out}$ on the retained pairs approach each other. Their average
is close to $\sigma^{\otimes n}$ by stationarity, and each factor of this product
gives a fair $\pm$ outcome. Hence the number $Q$ of $+$ outcomes satisfies
\begin{align}
 \bigl\|\operatorname{Law}(Q\mid B=b)-\operatorname{Bin}(n,1/2)\bigr\|_{\TV}
 \overset{\textnormal{measuring }Q}{\le}
 \Delta(\rho_b^{\rm out},\sigma^{\otimes n})\longrightarrow0,\qquad b=\pm1.
\end{align}
Even an optimal measurement on all the retained pairs guesses $B$ with probability $1/2+o(1)$.
\end{example}

\section{Replica entanglement equals entanglement cost} \label{sec_RE_EC}
Recall that  the entanglement cost is the optimal asymptotic rate at which maximally entangled pairs can be converted into copies of a bipartite state by local operations and classical communication (LOCC) with vanishing error. In technical terms, the entanglement cost is defined as
\begin{align}  \label{eq_def-entanglement-cost}
    E_C(\rho)\coloneqq \lim_{\eps \to 0} \limsup_{n \to \infty} \inf \Big \{ \frac{m}{n} : \inf_{\cC_n \in \LOCC} \frac{1}{2} \norm{ \cC_n(\Phi^{\otimes m}) - \rho^{\otimes n} }_1 \leq \eps \Big\}  \, ,
\end{align}
where $\norm{X}_1 \coloneqq \tr[|X|]$ is the trace norm with $|X|\coloneqq\sqrt{X^\dagger X}$.
Entanglement cost features a useful formula~\cite{HHT01}
\begin{align} \label{eq_hayden_formula}
    E_C(\rho) 
    = \lim_{n \to \infty} \frac{1}{n} E_F(\rho^{\otimes n}) 
    = \inf_{n \in \N}\frac{1}{n} E_F(\rho^{\otimes n})  \, ,
\end{align}
where $E_F(\rho)\coloneqq\min_{\{p_i \ket{\psi_i}\}}\{ \sum_i p_i H(\tr_{B}[\proj{\psi_i}]): \rho_{AB}=\sum_i p_i \proj{\psi_i} \}$ denotes the \emph{entanglement of formation}~\cite{bennett_mixed-state_1996}.

\begin{theorem} \label{thm_new_formula_EC}
Let $\rho_{AB} \in \St(A \otimes B)$, then 
\begin{align}
I_\infty^*(A:B)_{\rho} = E_C(\rho_{AB}) \, .
\end{align}
\end{theorem}
To prove this result, we introduce a variant of replica entanglement (given in~\cref{def_I_star}) in which we minimize over states invariant under the exchange of any two pairs $(A_i,B_i)$ and $(A_j,B_j)$.
For any $\rho_{AB} \in \St(A\otimes B)$ and $n \in \N$ consider the symmetric replica set
\begin{align}
\label{eq_replica_set_sym}
\cR_{\textnormal{sym}}^n(\rho)
:= \left\{ \sigma_{A^nB^n}\in\St(\cH_{AB}^{\otimes n}): \sigma_{A^n B^n} \textnormal{ is permutation-invariant}, \, \sigma_{A_iB_i}=\rho_{AB} \ \text{for every }i \right\}.
\end{align}
and 
\begin{align}\label{eq_def2}
\bar I_n^*(A\|B)_{\rho}:=\frac{1}{n} \min_{\sigma \in \cR_{\textnormal{sym}}^n(\rho)} H(A^n)_{\sigma} \qquad \textnormal{and} \qquad \bar I_\infty^*(A:B)_{\rho}:= \lim_{n \to \infty} \bar I_n^*(A\|B)_{\rho} \, ,
\end{align}
where the limit exists by~\cref{prop_new_formula_EF}.
By definition we clearly have $I_n^*(A\|B)_{\rho} \leq \bar I_n^*(A\|B)_{\rho}$ for all $n \in \N$ as we cannot decrease the minimum by adding the permutation invariance constraint.\footnote{We will see later in~\cref{cor_PI_not_for_free} that there exist states $\rho$ where $I_\infty^*(A:B)_{\rho} < \bar I_\infty^*(A:B)_{\rho}$.}
As we will show next $\bar I_\infty^*(A:B)_{\rho}$ features some nice properties.
For example it coincides with the entanglement of formation.
\begin{proposition} \label{prop_new_formula_EF}
Let $\rho_{AB} \in \St(A \otimes B)$, then 
\begin{align}
\bar I_\infty^*(A:B)_{\rho} = E_F(\rho_{AB}) \, .
\end{align}
\end{proposition}
\begin{proof}
We start by proving the easy direction, i.e.,
\begin{align}  \label{eq_easy_direction}
\limsup_{n\to\infty}\bar I_n^*(A\|B)_{\rho}\leq E_F(A:B)_{\rho}\, .
\end{align}
To see this, let $\rho_{AB}=\sum_i p_i \proj{\psi_i}$ be a finite optimal pure-state decomposition for $E_F$. Then we can write for $\omega_{A^n B^n}=\sum_i p_i \proj{\psi_i}^{\otimes n}$
\begin{align} \label{eq_relation_1}
\bar I_n^*(A\|B)_{\rho}
\overset{\textnormal{\Cshref{eq_def2}}}{=}
\frac{1}{n} \min_{\sigma \in \cR_{\textnormal{sym}}^n(\rho)} H(A^n)_{\sigma}
\leq \frac{1}{n} H(A^n)_{\omega}\, ,
\end{align}
where the final step uses $\omega_{A_i B_i}=\rho_{AB}$ for all $i$ and $\omega_{A^n B^n}$ is permutation invariant under exchange $(A_i,B_i) \leftrightarrow (A_j,B_j)$ for all $i,j \in [n]$. For $\tau^{(i)}_A=\tr_B[\proj{\psi_i}]$ we have 
\begin{align}
\omega_{A^n} = \tr_{B^n}[\omega_{A^n B^n}] = \sum_i p_i (\tr_B[\proj{\psi_i}])^{\otimes n} = \sum_i p_i (\tau^{(i)}_A)^{\otimes n} \, .
\end{align}
Using the almost convexity property of the von Neumann entropy~\cite[Equation (1)]{win16}, we obtain
\begin{align} 
 \frac{1}{n} H(A^n)_{\omega} 
\leq \sum_i p_i H\big(\tau^{(i)}_A\big) + \frac{1}{n}H(p)
 =E_F(\rho_{AB})+ o(1)\, . \label{eq_relation_2}
\end{align}
Combining~\cref{eq_relation_1,eq_relation_2} and taking the limsup proves~\cref{eq_easy_direction}.

It thus remains to prove the difficult direction, i.e.
\begin{align} \label{eq_hard_direction}
\liminf_{n\to\infty}\bar I_n^*(A\|B)_{\rho} \geq E_F(\rho_{AB})\, .
\end{align}
For each $n$, let $\sigma=\sigma^{(n)}$ be an optimizer for $\bar I_n^*(A\|B)_\rho$.
For all sufficiently large $n$, set $k=r=\lfloor n^{2/3}\rfloor$, so $k+r\le n$.
Since \smash{$\sigma^{(n)}_{A_1^n B_1^n}$} is permutation invariant, we can apply the exponential de Finetti theorem~\cite{renner_phd,renner07}  which states that there exist families \smash{$\{\omega^{(j,r)}_{n-k}\}_{j \in [J]}$} and $\{\tau_j \}_{j \in [J]}$ with \smash{$\omega^{(j,r)}_{n-k} \in \St^{n-k}(\cH_{AB},\tau_j^{\otimes n-k-r})$}, $\tau_j \in \St(\cH_{AB})$, and a probability distribution $\{ p_j \}_{j \in [J]}$ such that
\begin{align} \label{eq_exp_DF_sum_EF}
\norm{\sigma_{A^{n-k} B^{n-k}} - \sum_{j=1}^J p_j \omega^{(j,r)}_{n-k} }_1 \leq 3 k^d \ee^{- \frac{k(r+1)}{n}}=:\eps_{n,k,r} \, ,
\end{align}
where $d=(d_A d_B)^2$ is the one-site dimension of the symmetric purification
to which the exponential de Finetti theorem is applied~\cite[Theorem~1 and Lemma~2]{renner07}.
The finite ensemble with $J=\poly(n)$ follows from~\cite[Lemma~A.10]{MSR_stein_26}.
Note that $\St^{n-k}(\cH_{AB},\tau_j^{\otimes n-k-r})$ denotes the set of \smash{$\binom{n-k}{r}$}-almost-iid states along $\tau_j$ with defects of size $r$ as introduced in~\cite{MSR_almost_iid}.
Since $k(r+1)/n$ grows as $n^{1/3}$, we have $\eps_{n,k,r}=o(1)$.

We next observe that the entropy is stable under removing a small amount of subsystems, i.e.
\begin{align}
\frac{1}{n}H(A^n)_{\sigma}
\overset{\textnormal{chain rule}}{=} \frac{1}{n} H(A^{n-k})_{\sigma} + \frac{1}{n} H(A_{n-k+1}^n | A^{n-k})_\sigma 
&\geq \frac{1}{n} H(A^{n-k})_{\sigma} - \frac{k}{n} \log d_A \nonumber  \\
&=\frac{1}{n-k} H(A^{n-k})_{\sigma} - o(1) \, , \label{eq_green_Star_DS} 
\end{align}
where the final step uses that the entropy is bounded by the logarithm of the dimension.
The continuity of entropy~\cite{audenaert07,petz_Entropybook} and~\cref{eq_exp_DF_sum_EF} yield
\begin{align}
\frac{1}{n-k} H(A^{n-k})_{\sigma}
&\geq \frac{1}{n-k} H(A^{n-k})_{\sum_{j=1}^J p_j \omega^{(j,r)}_{n-k} }  - o(1)\nonumber  \\
\overset{\textnormal{concavity}}&{\geq} \sum_{j=1}^J p_j\frac{1}{n-k} H(A^{n-k})_{\omega^{(j,r)}_{n-k}} - o(1)\nonumber  \\
\overset{\textnormal{\cite[Thm.~4.1]{MSR_almost_iid}}}&{\geq}\sum_{j=1}^J p_j H(A)_{\tau_j} - o(1) \nonumber  \\
&\geq \sum_{j=1}^J p_j E_F(\tau_j) - o(1)\nonumber  \\
\overset{\textnormal{convexity}}&{\geq} E_F\Big(\sum_{j=1}^J p_j \tau_j\Big) - o(1) \, . \label{eq_organge_STar_DS}
\end{align}
For the almost-iid entropy step, put $x:=r/(n-k)$. Tracing out $B$ sitewise
preserves the almost-iid property along $(\tau_j)_A$~\cite[Remark~2.4(e)]{MSR_almost_iid}.
With trivial conditioning and $\alpha=1+\sqrt{x}$, the lower bound
in~\cite[Eqs.~(96)--(97)]{MSR_almost_iid} has error
$O_{d_A}(\sqrt{x}\log(1/x))=o(1)$, since its parameter $\eta$ is at most
$2+\sqrt{d_A}$. This bound is independent of $j$ and hence also holds after averaging.
We next observe that $\sum_{j=1}^J p_j \tau_j$ is close to $\rho_{AB}$ in trace distance because
\begin{align}
\norm{\rho_{AB} - \sum_{j=1}^J p_j \tau_j}_1 
\overset{\textnormal{triangle}}&{\leq} \norm{\sigma_{A_i B_i} - \sum_{j=1}^J p_j \tr_{n-k-1}[\omega^{(j,r)}_{n-k}]}_1 + \norm{\sum_{j=1}^J p_j \tr_{n-k-1}[\omega^{(j,r)}_{n-k}] - \sum_{j=1}^J p_j \tau_j}_1 \nonumber \\
\overset{\textnormal{contractivity \& triangle}}&{\leq} \norm{\sigma_{A^{n-k} B^{n-k}}-\sum_{j=1}^J p_j \omega^{(j,r)}_{n-k}}_1 + \sum_{j=1}^J p_j  \norm{\tr_{n-k-1}[\omega^{(j,r)}_{n-k}]- \tau_j}_1\nonumber  \\
\overset{\textnormal{\Cshref{eq_exp_DF_sum_EF} \& \cite[Prop.~2.6]{MSR_almost_iid}}}&{\leq} \eps_{n,k,r} + 4 \sqrt{\frac{r}{n-k}}
=o(1) \, . \label{eq_closeness_EF}
\end{align}
The continuity of entanglement of formation~\cite[Corollary~4]{win16} thus implies
\begin{align}
\bar I_n^*(A\|B)_\rho
\overset{\textnormal{choice of }\sigma}{=}\frac{1}{n}H(A^n)_{\sigma}
\overset{\textnormal{\Cshref{eq_green_Star_DS,eq_organge_STar_DS,eq_closeness_EF}}}{\geq} E_F(\rho_{AB}) - o(1) \, .
\end{align}
Taking the liminf proves~\cref{eq_hard_direction}. Together with~\cref{eq_easy_direction},
this proves that the limit in~\cref{eq_def2} exists and equals $E_F(\rho_{AB})$.
\end{proof}
By definition we have 
\begin{align}
I_\infty^*(A:B)_{\rho} \leq \bar I_\infty^*(A:B)_{\rho} \, . \label{eq_relation_bar}
\end{align}
We next show that this inequality can be strict. This implies that there exist states $\rho_{AB}$ for which the optimizer for $I_n^*(A\|B)_{\rho}$ is not permutation invariant.
\begin{corollary} \label{cor_PI_not_for_free}
There exists $\rho_{AB} \in \St(A \otimes B)$ such that $I_\infty^*(A:B)_{\rho} < \bar I_\infty^*(A:B)_{\rho}$.
\end{corollary}
\begin{proof}
There exists $\rho_{AB} \in \St(A \otimes B)$ such that
\begin{align}
I_\infty^*(A:B)_{\rho}
\overset{\textnormal{\cref{thm_new_formula_EC}}}{=} E_C(\rho_{AB}) 
< E_F(\rho_{AB})
\overset{\textnormal{\cref{prop_new_formula_EF}}}{=} \bar I_\infty^*(A:B)_{\rho} \, ,
\end{align}
where the strict inequality is due to~\cite{hastings09,shor_additivity_04}.
\end{proof}

\begin{proof}[Proof of~\cref{thm_new_formula_EC}]
We start by noting that for all $m \in \N$
\begin{align}
I_\infty^*(A:B)_{\rho}
\overset{\textnormal{\Cshref{lem_additivity}}}{=} \frac{1}{m} I_\infty^*(A^m:B^m)_{\rho^{\otimes m}} 
\leq  \frac{1}{m}  \bar I_\infty^*(A^m:B^m)_{\rho^{\otimes m}} 
\overset{\textnormal{\Cshref{prop_new_formula_EF}}}&{=}   \frac{1}{m} E_F(\rho^{\otimes m}) \, .
\end{align}
Taking $m \to \infty$ and using~\cref{eq_hayden_formula} yields $I_\infty^*(A:B)_{\rho} \leq E_C(\rho)$.
To see the other direction, 
\begin{align}
I_\infty^*(A:B)_{\rho}
\overset{\textnormal{\Cshref{def_I_star}}}{=} \lim_{n \to \infty}  \frac{1}{n} \min_{\sigma\in\cR^n(\rho)} H(A^n)_\sigma
\geq \lim_{n \to \infty}  \frac{1}{n} \min_{\sigma\in\cR^n(\rho)} E_C(\sigma) 
\overset{\textnormal{\Cshref{cor_equal_marginals}}}{\geq} E_C(\rho) \, .
\end{align}
\end{proof}

\begin{remark}[Replica mutual information equals classical-squashed entanglement] \label{rmk_broadcast_quantity}
A similar quantity to the replica entanglement has been introduced in~\cite{PCMH09}, where the local entropy in~\cref{def_I_star} is replaced by the mutual information, i.e.
\begin{align}
\hat I_{n}(A:B)_{\rho}:= \frac{1}{2n} \min_{\sigma \in \cR^n(\rho)} I(A^n:B^n)_{\sigma } \quad \textnormal{and} \quad
\hat I^{\mathrm{sym}}_{n}(A:B)_{\rho}:= \frac{1}{2n} \min_{\sigma \in \cR_{\mathrm{sym}}^n(\rho)} I(A^n:B^n)_{\sigma} 
\end{align}
and their limits
\begin{align}
\hat I_{\infty}(A:B):= \lim_{n \to \infty} \hat I_{n}(A:B)_{\rho} \quad \textnormal{and} \quad
\hat I^{\mathrm{sym}}_{\infty}(A:B):= \lim_{n \to \infty} \hat I^{\mathrm{sym}}_{n}(A:B)_{\rho} \,.
\end{align}
Here we prove that
\begin{align} \label{eq_replica_MI}
\hat I_{\infty}(A:B) = E^{\infty}_{\mathrm{sq,c}}(\rho_{AB}) \qquad \textnormal{and} \qquad 
\hat I^{\mathrm{sym}}_{\infty}(A:B) = E_{\mathrm{sq,c}}(\rho_{AB}) \, .
\end{align}
The first statement of~\cref{eq_replica_MI} follows by
\begin{align}
E_{\mathrm{sq,c}}^{\infty}(\rho_{AB})
\overset{\textnormal{\Cshref{cor_equal_marginals}}}{\leq} \hat I_{\infty}(A:B)_{\rho}
\overset{\textnormal{\cite[Thm.~3]{PCMH09}}}{\leq} E_{\mathrm{sq,c}}^{\infty}(\rho_{AB}) \, .
\end{align}
The second statement of~\cref{eq_replica_MI} is given in~\cite[Theorem~4]{PCMH09}.\footnotemark
\end{remark}
\footnotetext{\cite[Theorem~4]{PCMH09} does not give a detailed proof. The statement follows by essentially the same argument as in the proof of~\cref{prop_new_formula_EF} above.}
Note that there exist density matrices $\rho_{AB} \in \St(AB)$ such that $E_{\mathrm{sq,c}}^{\infty}(\rho_{AB}) < E_C(\rho_{AB})$.
To see this, let \smash{$\rho_{AB} = \frac{P_{-}}{3}$} be the two-qutrit antisymmetric state where $P_{-}$ projects onto the three-dimensional antisymmetric subspace. Then
\begin{align}
E_{\mathrm{sq,c}}^{\infty}(\rho_{AB}) 
\leq \tfrac{1}{2}I(A:B)_{\rho}
= \tfrac{1}{2} \log 3
<1
\overset{\textnormal{\cite[Cor.~3]{yura03}}}{=} E_C(\rho_{AB}) \, .
\end{align}
\paragraph{Approximate replicas.}
Demanding that every marginal equals $\rho$ exactly is an idealization. If the constraint is imposed only approximately and on average, i.e., if one merely requires that the average single-system marginal is close to $\rho$, the resulting set of states contains all notions of approximate iid structure mentioned in the introduction, and is in this sense the weakest notion of a copy. In general, an optimization over this larger set need not have the same value as the optimization over $\cR^n(\rho)$. For the quantity studied in this work, however, the two coincide asymptotically.
To see this, we need the following two technical results.
\begin{corollary} \label{cor_helper_approximate}
Let $\sigma_{A^n B^n} \in \St(A^n \otimes  B^n)$ and let $\bar \rho_{AB} := \frac{1}{n} \sum_{i = 1}^n \sigma_{A_i B_i}$. Then
\begin{align}
E_C(\sigma_{A^n B^n}) \geq n E_C(\bar \rho_{AB}) \, .
\end{align}
\end{corollary}
\begin{proof}
For a permutation $\pi$ of $\{1,\ldots,n\}$, let $U_{\pi}= U^{\pi}_{A^n} \otimes  U^{\pi}_{B^n}$ be the unitary that permutes the $n$ pairs accordingly, and define
\begin{align} \label{eq_bar_sigma}
\bar \sigma := \frac{1}{n!} \sum_{\pi} U_{\pi} \sigma U_{\pi}^\dagger \, .  
\end{align}
Every marginal $\bar \sigma_{A_i B_i}$ equals $\bar \rho_{AB}$\footnote{After a uniformly random permutation of the pairs, position $i$ is equally likely to hold any of the $n$ original pairs. Its marginal is therefore their average, $\bar \rho_{AB}$.} and hence $\bar \sigma \in \cR^n(\bar \rho)$. As a result
\begin{align}
n E_C(\bar \rho_{AB}) 
\overset{\textnormal{\Cshref{cor_equal_marginals}}}{\leq} E_C(\bar \sigma_{A^n B^n})
\overset{\textnormal{convexity \& \Cshref{eq_bar_sigma}}}{\leq} \frac{1}{n!} \sum_{\pi} E_C(U_{\pi} \sigma_{A^n B^n } U_{\pi}^\dagger) 
= E_C(\sigma_{A^n B^n}) \, .
\end{align}
\end{proof}

\begin{corollary} \label{cor_helper_2}
Let $\rho_{AB} \in \St(A \otimes B)$ and $(\sigma_n)_{n \in \N}$ be a family of $\sigma_n  \in \St(A^n \otimes B^n)$ such that $\bar \rho_n := \frac{1}{n} \sum_{i=1}^n \sigma_{A_i B_i}$ satisfies $\lim_{n \to \infty} \norm{\bar \rho_n - \rho_{AB}}_1 = 0$. Then
\begin{align}
\liminf_{n \to \infty} \frac{1}{n} H(A^n)_{\sigma_n}
\geq E_C(\rho_{AB}) \, .
\end{align}
\end{corollary}
\begin{proof}
Note that
\begin{align}
\liminf_{n \to \infty} \frac{1}{n} H(A^n)_{\sigma_n}
\geq \liminf_{n \to \infty} \frac{1}{n} E_C(\sigma_n)
\overset{\textnormal{\Cshref{cor_helper_approximate}}}{\geq} \liminf_{n \to \infty} E_C(\bar \rho_{n})
\overset{\textnormal{continuity}}{=} E_C( \rho_{AB}) \, .
\end{align}
\end{proof}
The assumption of~\cref{cor_helper_2} is satisfied if every marginal of $\sigma_n$ is $\eps_n$-close to $\rho_{AB}$ with $\eps_n \to 0$, and it tolerates $o(n)$ systems with arbitrary marginals. Since exact replicas satisfy it as well, the smallest local entropy per system is asymptotically the same whether the marginal constraint is imposed exactly or only approximately and on average.

\paragraph{Acknowledgements.}
We thank Mario Berta, Marco Tomamichel, and Henrik Wilming for discussions on the reflected entropy~\cite{lemm23}. We also thank Matthias Christandl for answering questions on entanglement measures after presenting partial results of this work at the SwissMAP workshop in Les Diablerets in February 2024.  Finally, we thank Lukas Schmitt for discussions on the superadditivity-like property presented in~\cref{sec_superadditivity}.
GM and RR acknowledge support from the Swiss National Science Foundation via projects No.~200021E\_232425 and 2000-1E\_239000, the NCCR SwissMAP, the ETH Zurich Quantum Center, the CHIST-ERA project MoDIC, and the Klaus Tschira Foundation.

\paragraph{AI statement.}
The construction of the decorrelation channel was provided by GPT-6 Astra which was essential for the proof of~\cref{thm:main}. Claude Fable 5.2 helped with formulations in the introduction and literature checks. The rest of the manuscript was done without the help of AI.
\appendix
\section{Properties of the replica entanglement} \label{sec_RE}
Note that the minimum in~\cref{def_I_star} is attained as we minimize a continuous function over a compact set.
Fekete's subadditivity lemma~\cite{fekete23} together with the following lemma ensures that the limit in~\cref{eq_I_infty} exists and that the final step in~\cref{eq_I_infty} is correct.
\begin{lemma}[Subadditivity] \label{lem_subadd_fekete}
For any $\rho_{AB} \in \St(A\otimes B)$, the sequence $(a_n)_{n \in \N}$ with $a_{n}:=n I_n^*(A\|B)_{\rho}$ is subadditive, i.e.~$a_{n+m} \leq a_{n} + a_m$ for all $n,m \in \N$. 
\end{lemma}
\begin{proof}
Let $\sigma^{(k)}$ denote the optimizer for $I^{*}_{k}(A:B)_{\rho}$ for all $k \in \N$. Then,
\begin{align}
a_{n+m}
=H(A_1^{n+m})_{\sigma^{(n+m)}}
\leq H(A_1^{n+m})_{\sigma^{(n)} \otimes \sigma^{(m)}} 
=H(A_1^n)_{\sigma^{(n)}} + H(A_1^{m})_{\sigma^{(m)}}
=a_{n} + a_m \, ,
\end{align}
where the inequality step follows since $\sigma^{(n)} \otimes \sigma^{(m)}$ is feasible but not necessarily optimal.
\end{proof}

\begin{lemma}[Rank of an optimizer] \label{lem_Renato_symmetry_0}
Let $\rho_{AB}\in\St(A\otimes B)$ and put $d=d_A d_B$. For every $n\in\N$
there is an optimizer $\sigma^{(n)}\in\cR^n(\rho)$ for $I_n^*(A\|B)_\rho$
whose rank $s$ satisfies
\begin{align}
 s^2\le 1+n(d^2-1) \, .
\end{align}
\end{lemma}

\begin{proof}
The replica set $\cR^n(\rho)$ is compact and convex. Decompose a minimizer of $H(A^n)_\sigma$ into a convex combination of extreme points of this set.
By concavity of entropy, at least one of these extreme points is also a minimizer. Denote it by $\sigma$ and let $s=\rank(\sigma)$.

The Hermitian operators $X$ supported on $\supp(\sigma)$ form a real vector space of dimension $s^2$. The condition $\tr X=0$ imposes one linear constraint. Each pair marginal $X_{A_iB_i}$ is then a traceless Hermitian operator on a $d$-dimensional space, so requiring it to vanish imposes at most $d^2-1$ further real linear constraints. If $s^2>1+n(d^2-1)$, there is a nonzero $X$ satisfying all these constraints. Since $\sigma$ is strictly positive on its support, $\sigma+tX$ and $\sigma-tX$ are positive for all sufficiently small $t>0$. Both belong to $\cR^n(\rho)$ and have midpoint $\sigma$, contradicting extremality.
\end{proof}

\begin{lemma} \label{lem_Renato_symmetry_1}
For any $\rho_{AB}\in\St(A\otimes B)$ there is a sequence of optimizers
$\sigma^{(n)}\in\cR^n(\rho)$ for $I_n^*(A\|B)_\rho$ such that
\begin{align} \label{eq_claim_1}
 I_\infty^*(A:B)_\rho
 = \lim_{n\to\infty}\frac{1}{n} H(A^n)_{\sigma^{(n)}}
 = \lim_{n\to\infty}\frac{1}{n} H(B^n)_{\sigma^{(n)}}
\end{align}
and
\begin{align} \label{eq_claim_2}
 \lim_{n\to\infty}\frac{1}{n} H(A^nB^n)_{\sigma^{(n)}}=0 \, .
\end{align}
\end{lemma}

\begin{proof}
For each $n$, choose an optimizer $\sigma^{(n)}$ as in~\cref{lem_Renato_symmetry_0}.
With $d=d_A d_B$, its joint entropy satisfies
\begin{align}
 0\le H(A^nB^n)_{\sigma^{(n)}}
 \le \log\rank(\sigma^{(n)})
 \le \tfrac12\log\bigl(1+n(d^2-1)\bigr).
\end{align}
Dividing by $n$ gives~\cref{eq_claim_2}. By optimality,
$\frac{1}{n}H(A^n)_{\sigma^{(n)}}=I_n^*(A\|B)_\rho$, which converges to
$I_\infty^*(A:B)_\rho$ by~\cref{eq_I_infty}. The Araki--Lieb
inequality~\cite{AL70} gives
\begin{align}
 \bigl|H(A^n)_{\sigma^{(n)}}-H(B^n)_{\sigma^{(n)}}\bigr|
 \le H(A^nB^n)_{\sigma^{(n)}}.
\end{align}
Hence $\frac{1}{n} H(B^n)_{\sigma^{(n)}}$ has the same limit, proving~\cref{eq_claim_1}.
\end{proof}

An immediate consequence of~\cref{lem_Renato_symmetry_1} is that $I_\infty^*(A:B)_{\rho}$ is symmetric under exchange of $A$ and $B$. 
\begin{corollary}[Symmetry] \label{cor_symmetry}
Let $\rho_{AB} \in \St(A\otimes B)$, then 
\begin{align}
I_\infty^*(A:B)_{\rho} = I_\infty^*(B:A)_{\rho} \ .
\end{align}
\end{corollary}
\begin{proof}
According to~\Cref{lem_Renato_symmetry_1} there exists $\sigma^{(n)}$ such that
\begin{align} \label{eq_symmetry1}
I_\infty^*(A:B)_{\rho} = \lim_{n\to \infty} \frac{1}{n}  H(A_1^n)_{\sigma^{(n)}} = \lim_{n \to \infty} \frac{1}{n}H(B_1^n)_{\sigma^{(n)}}\, .
\end{align}
Since $\sigma_{A_i B_i}^{(n)}=\rho_{AB}$ for all $i$,~\cref{eq_symmetry1} implies $I_\infty^*(A:B)_{\rho} \geq I_\infty^*(B:A)_{\rho}$. As this holds for any $A$ and $B$, interchanging their roles proves the opposite direction.
\end{proof}

\begin{lemma}[Extensive] \label{lem_additivity}
Let $m \in \N$ and $\rho_{AB} \in \St(A\otimes B)$, then 
\begin{align}
I_{\infty}^*(A^m:B^m)_{\rho^{\otimes m}} = m I_{\infty}^*(A:B)_{\rho} \, .
\end{align}
\end{lemma}
\begin{proof}
Fix $m$ and let $n\in\N$. Choose an optimizer $\omega$ for
$I_n^*(A^m\|B^m)_{\rho^{\otimes m}}$. Each of its $n$ blocks of $m$ pairs
has marginal $\rho^{\otimes m}$, so each of the $mn$ individual pairs has
marginal $\rho$. Hence since $\omega\in\cR^{mn}(\rho)$ we find
\begin{align}
 m I_{mn}^*(A\|B)_\rho
\leq \frac{1}{n}H(A^{mn})_\omega
= I_n^*(A^m\|B^m)_{\rho^{\otimes m}} \, .
\end{align}
Conversely, let $\sigma$ be an optimizer for $I_n^*(A\|B)_\rho$. Take $m$
independent copies of $\sigma$ and form block $j$ from the $j$th pair in each
copy. These $m$ pairs have joint marginal $\rho^{\otimes m}$ for every
$j\in\{1,\ldots,n\}$. Thus
\begin{align}
 I_n^*(A^m\|B^m)_{\rho^{\otimes m}}
\leq \frac{1}{n}H(A^{mn})_{\sigma^{\otimes m}}
=\frac{m}{n}H(A^n)_\sigma
= m I_n^*(A\|B)_\rho \, .
\end{align}
For fixed $m$, both $I_{mn}^*(A\|B)_\rho$ and $I_n^*(A\|B)_\rho$ converge to
$I_\infty^*(A:B)_\rho$ by~\cref{eq_I_infty}. Taking $n\to\infty$ in the two
inequalities gives $I_\infty^*(A^m:B^m)_{\rho^{\otimes m}}=m I_\infty^*(A:B)_\rho$.
\end{proof}

\begin{lemma}[Monotonicity] \label{thm_monotonicity}
Let $\rho_{ABC} \in \St(A \otimes B \otimes C)$ and $n\in \N$, $n\geq 2$, then
\begin{align}
I^*_{n}(A\|BC)_{\rho} \geq I^*_{n}(A\|B)_{\rho}  \, .
\end{align}
\end{lemma}
\begin{proof}
Let $\sigma^{(n)}_{A_1^n B_1^n C_1^n}$ be the optimizer for $I^*_{n}(A\|BC)_{\rho}$, i.e., 
\begin{align}
I^*_{n}(A\|BC)_{\rho}
= \frac{1}{n} H(A_1^n)_{\sigma^{(n)}}
\geq I^*_{n}(A\|B)_{\rho} \, ,
\end{align}
since $\sigma^{(n)}_{A_1^n B_1^n}$ is a feasible (but not necessarily optimal) state for $I^*_{n}(A\|B)_{\rho}$.
\end{proof}
\Cref{thm_monotonicity} together with~\cref{cor_symmetry} implies that $I^*_{\infty}$ is monotone under partial trace in both arguments.
\section{Technical results}\label{app_technical}
We first derive the continuity estimates used in the proof
of~\cref{thm:main}.

\begin{lemma}[Asymptotic continuity]\label{lem:abstract-regularized-continuity}
Suppose $E$ satisfies Assumptions~\ref{ass:abstract-basic}, \ref{ass:abstract-tensor}, and~\ref{ass:abstract-local-continuity}.
Let $\rho,\omega\in\St(AB)$ with
$\Delta(\rho,\omega)\le\varepsilon\le\frac12$, and put $d_B=\dim B$.
For every bipartite state $\Omega$ on arbitrary finite registers $A'B'$,
\begin{align}\label{eq:abstract-tensor-continuity}
 |E(\rho\otimes\Omega)-E(\omega\otimes\Omega)|
 \le f_{d_B}(\sqrt{2\varepsilon}) \, ,
\end{align}
where $f_{d_B}(\cdot)$ is defined in~\cref{eq:abstract-local-continuity}.
In particular, taking $A',B'$ trivial gives
\begin{align}\label{eq:abstract-asymptotic-continuity}
 |E(\rho)-E(\omega)|
 \le f_{d_B}(\sqrt{2\varepsilon}).
\end{align}
The same bound holds after regularization, i.e.
\begin{align}\label{eq:abstract-regularized-continuity}
 |E^\infty(\rho)-E^\infty(\omega)|
 \le f_{d_B}(\sqrt{2\varepsilon}).
\end{align}
\end{lemma}
\begin{proof}
The coupling result~\cite[Proposition~5]{win16} gives a purification
$\ket\psi_{ABR}$ of $\omega$ and a state $\Theta_{ABR}$ such that $\Theta_{AB}=\rho$, $\Theta_R=\psi_R$, and  $\|\sqrt\Theta\sqrt{\proj\psi}\|_1\ge1-\varepsilon$.
By Uhlmann's theorem~\cite{Uhl76}, $\Theta$ has a purification
$\ket\Phi_{ABRQ}$ satisfying
\begin{align}
 \bigl\|\ket\Phi-\ket\psi\otimes\ket0_Q\bigr\|
 \le \sqrt{2\varepsilon}\le 1 \, .
\end{align}
Assign the new register $Q$ to Alice, and tensor both vectors with
a purification $\ket\upsilon_{A'B'R'}$ of $\Omega$.
Their $B'RR'$ marginals agree because $\Theta_R=\psi_R$.
Note that
\begin{align}
\tr_{Q}[\tr_R[\proj{\Phi}] \otimes \Omega]
= \tr_{RQ}[\proj{\Phi}] \otimes \Omega
=\Theta_{AB} \otimes \Omega
=\rho \otimes \Omega  \, . \label{eq_miss_DS}
\end{align}
We can therefore use Assumption~\ref{ass:abstract-local-continuity}
with $X=AQA'$, $Y=B'$, and $Z=RR'$. It gives
\begin{align}
 E(\rho\otimes\Omega)
 \overset{\textnormal{\Cshref{eq_miss_DS}}}{\le}
 E\bigl((\tr_R\proj\Phi)\otimes\Omega\bigr)
 \overset{\textnormal{\Cshref{eq:abstract-local-continuity}}}&{\le}
 E\bigl((\omega\otimes\proj0_Q)\otimes\Omega\bigr)
       +f_{d_B}(\sqrt{2\varepsilon})\notag\\
&= E(\omega\otimes\Omega)+f_{d_B}(\sqrt{2\varepsilon}).
\end{align}
Interchanging $\rho,\omega$ proves~\cref{eq:abstract-tensor-continuity}.
Replace the $n$ factors of $\omega^{\otimes n}$ by $\rho$ one at
a time. Each replacement has the same bound, independent of the
other $n-1$ factors, so
\begin{align}
 \frac1n\bigl|E(\rho^{\otimes n})-E(\omega^{\otimes n})\bigr|
 \overset{\textnormal{\Cshref{eq:abstract-tensor-continuity}}}{\le}
 f_{d_B}(\sqrt{2\varepsilon}).
\end{align}
Taking $n\to\infty$ proves~\cref{eq:abstract-regularized-continuity}.
By the explicit logarithmic dimension dependence
in~\cref{eq:abstract-local-continuity}, these bounds prove asymptotic
continuity of both $E$ and $E^\infty$.
\end{proof}

The proof of~\cref{lem:count-independence} also uses the following estimate for a translated multinomial count.
\begin{lemma} \label{lem_count_translation}
Let $s\ge1$ and $z\in\mathbb Z^r$ with $\sum_i z_i=0$ and $\mu_s$ be the distribution defined in~\cref{eq:multinomial}.
Then,
\begin{equation}\label{eq:count-translation}
 \|\mu_s(\cdot-z)-\mu_s\|_1\le C_\sigma\|z\|_1/\sqrt s\, .
\end{equation}
\end{lemma}
\begin{proof}
Put $a_s(y)=\sqrt{\mu_s(y)}$, extended by zero to $\mathbb Z^r$,
and $p_*:=\min_i p_i$. The square-root estimate
\cref{eq:pointer-root-distance}, with $N=s$, already controls a unit transfer:
\begin{align}
 \|a_s(\cdot-e_i+e_j)-a_s\|_2
 =\|(T_i-T_j)\ket{a_s}\| 
 \le\|T_i\ket{a_s}-\ket{a_{s-1}}\|
       +\|T_j\ket{a_s}-\ket{a_{s-1}}\|
 \le\frac{2}{\sqrt{s p_*}}.
\end{align}
Here the equality is just a reindexing of the lattice sum.
Pairing the positive and negative coordinates of $z$ writes it as
$\|z\|_1/2$ unit transfers. Since translations preserve the $\ell_2$ norm,
the triangle inequality along these transfers gives
$\|a_s(\cdot-z)-a_s\|_2\le\|z\|_1/\sqrt{s p_*}$.
Finally, factor the difference of squares and apply Cauchy--Schwarz:
\begin{align}
 \|\mu_s(\cdot-z)-\mu_s\|_1
 &\le\|a_s(\cdot-z)-a_s\|_2\,
       \|a_s(\cdot-z)+a_s\|_2
 \le\frac{2\|z\|_1}{\sqrt{s p_*}},
\end{align}
where $\|a_s\|_2=1$. This proves the claim with $C_\sigma=2/\sqrt{p_*}$.
\end{proof}

\section[Why cooling is needed: calculation]{Calculation for~\cref{rem:why-thermal}}\label{app:why-thermal}
We verify \cref{eq:phase-count-means} and show that omitting the thermal
channel prevents decorrelation. Let $\zeta_n$ be the joint state prepared
in \cref{rem:why-thermal}, and denote its output without thermal collisions by
\begin{equation}
 \Omega_n:=\bigl((\tr_{n+1,\ldots,N}\circ\SYM_N\circ\mathcal A_n)
                 \otimes\mathcal I_R\bigr)(\zeta_n).
\end{equation}
The majority bit is fair, including ties, so its marginal is
$\rho_R=(\zeta_n)_R=\tfrac12(\proj{+1}_R+\proj{-1}_R)$.
Write the preparation signs as $\epsilon_1,\ldots,\epsilon_n$, put
$H=\sum_a\epsilon_a$ and $S_n=(2Q-n)/\sqrt n$, and let $\delta$ be
the rejection probability. All sign strings have the same
$\{\ket1,\ket2\}$ measurement probabilities, so rejection is
independent of the signs and hence of $B$.
Define
\begin{align}
 g_n:=\sum_{z\in\mathcal X_{n-1}}\mu_{n-1}(z)
       \sum_{m\in\mathcal X_k}
       \sqrt{\mu_N(z+e_1+m)\mu_N(z+e_2+m)}\, .
 \label{eq:phase-overlap}
\end{align}
For a real vector $\alpha\ket1+\beta\ket2$, the unnormalized
contribution to the mean $\pm$ outcome is $2\alpha\beta$.
Fix an original pair $a$. For count $z$ of the other $n-1$ input
pairs and appended count $m$, the filters in~\cref{eq:product-word}
give the contribution $2\frac2{\sqrt5}\frac{\epsilon_a}{\sqrt5}
 \sqrt{\mu_N(z+e_1+m)\mu_N(z+e_2+m)}$.
Averaging over $z\sim\mu_{n-1}$ and summing over $m$ yields
$(4/5)\epsilon_a g_n$, already weighted by the probability of
acceptance. Summing over the original pairs therefore gives
$(4/5)g_nH$. Appended eigenstates have mean outcome zero.
After shuffling, each pair is retained with probability $n/N$,
and $S_n$ divides the retained sum by $\sqrt n$.
Rejection contributes zero to $\mathbb E(S_nB)$: its probability
and fallback state are independent of the fair bit $B$.
Finally, $B$ records the majority sign, so $BH=|H|$. Thus
\begin{align}\label{eq:phase-moment}
 M_n:=\mathbb E(S_nB)
 =\frac45\frac nN g_n\frac{\mathbb E(BH)}{\sqrt n}
 =\frac45\frac nN g_n\frac{\mathbb E(|H|)}{\sqrt n}\, .
\end{align}

To bound $g_n$, first allow arbitrary integer entries of $m$ with
total $k$ in \cref{eq:phase-overlap}. For every $z$, this gives the
full pointer overlap $1-e_N^2/2$, with $e_N$ from \cref{eq_def_eN}.
The omitted terms are nonnegative. For each such term, weighted
arithmetic--geometric mean gives
\begin{equation}
 \sqrt{\mu_N(z+e_1+m)\mu_N(z+e_2+m)}
 \le\frac{p_1\mu_N(z+e_1+m)+p_2\mu_N(z+e_2+m)}
              {2\sqrt{p_1p_2}}.
\end{equation}
Summing over omitted $m$ and averaging $z\sim\mu_{n-1}$ makes the
numerator exactly the rejection probability $\delta$: the extra
input pair has label $i$ with probability $p_i$.
Consequently
\begin{align}
 0\le1-g_n
 \le\frac{e_N^2}{2}+\frac{\delta}{2\sqrt{p_1p_2}}
 =\frac{e_N^2}{2}+\frac{5\delta}{4}
 =O(N^{-1}+n/k^2)=o(1),
 \label{eq:phase-overlap-limit}
\end{align}
using \cref{eq_def_eN,to:padding-rejection}.
The binomial identity
\smash{$\mathbb E(|H|)=n2^{1-n}\binom{n-1}{\lfloor(n-1)/2\rfloor}$} and
Stirling's formula give
$\mathbb E(|H|)/\sqrt n\to\sqrt{2/\pi}$, so
\begin{align} \label{eq_limit_M}
\lim_{n \to \infty} M_n = \frac{4}{5}\sqrt{2/\pi} \,  .
\end{align}

The accepted system marginal is diagonal in the eigenvector-word
basis. Measuring it in the $\pm$ basis therefore gives independent
fair outcomes, conditional on acceptance. In particular,
\begin{align}\label{eq:phase-second-moment}
\mathbb E(S_n\mid\textnormal{acceptance})=0 \qquad \textnormal{and} \qquad \mathbb E(S_n^2\mid\textnormal{acceptance})=1 \, .
\end{align}
Since acceptance is independent of $B$, the two conditional means
of $S_n$ are $\pm M_n/(1-\delta)$. This proves
\cref{eq:phase-count-means}.

To turn the mean separation into a trace-distance lower bound, we use the
second moment in~\cref{eq:phase-second-moment}. Write the actual output probabilities as
\begin{align}
 p_\pm(v):=\PP(S_n=v,B=\pm1),
 \qquad \textnormal{and} \qquad d(v):=p_+(v)-p_-(v)\, .
\end{align}
Rejection cancels in this difference, so
$|d(v)|\le\PP(S_n=v,\textnormal{acceptance})$. Since $M_n=\sum_vv\,d(v)$,
\begin{align}
 M_n^2
 \overset{\textnormal{Cauchy--Schwarz}}{\le}\left(\sum_vv^2|d(v)|\right)\sum_v|d(v)|
 \overset{\textnormal{\Cshref{eq:phase-second-moment}}}{\le}(1-\delta)\sum_v|d(v)|\, . \label{eq_ex_amost_done}
\end{align}
Let $\theta_n$ be any state on $C^{\otimes n}$, and let $q(v)$ be the law
of $S_n$ obtained by measuring $\theta_n$.
For the product $\theta_n\otimes\rho_R$, the fair bit $B$ is
independent of $S_n$, so both joint probabilities are $q(v)/2$.
Measuring $S_n$ and $B$ cannot increase trace distance. Hence
\begin{align}
 \Delta(\Omega_n,\theta_n\otimes\rho_R)
 \overset{\textnormal{measurement}}&{\ge}
 \frac12\sum_v\left(
 \left|p_+(v)-\frac{q(v)}2\right|
 +\left|p_-(v)-\frac{q(v)}2\right|\right)\notag\\
 \overset{\textnormal{triangle}}&{\ge}
 \frac12\sum_v|p_+(v)-p_-(v)|
 =\frac12\sum_v|d(v)|
 \overset{\textnormal{\Cshref{eq_ex_amost_done}}}{\ge}
 \frac{M_n^2}{2(1-\delta)}\, .
\end{align}
Since $\delta\to0$, \cref{eq_limit_M} gives
\begin{equation}
 \liminf_{n\to\infty}\Delta(\Omega_n,\theta_n\otimes\rho_R)
 \ge\frac{16}{25\pi}>0.
\end{equation}
In particular, choosing $\theta_n=\sigma^{\otimes n}$ shows that
\cref{eq:decorrelation} fails without the thermal channel.


\section{Verification of the entanglement assumptions}
\label{app:abstract-entanglement}
We verify Assumptions~\ref{ass:abstract-basic}--\ref{ass:abstract-local-continuity}
for $E_F$, $E_{\mathrm{sq},c}$, and $E_R$.
Let $g(u)=(1+u)h(u/(1+u))$, where $h$ is the binary entropy, and
let $f_d$ be as defined in~\cref{eq:abstract-local-continuity}.
For $\rho,\omega \in \St(BY)$ with $\Delta(\rho,\omega)\le\varepsilon\le1$ and $d=\dim B$ continuity of conditional entropy gives
\begin{align}\label{eq:abstract-conditional-continuity}
 \left|H(B|Y)_\rho-H(B|Y)_\omega\right|
 \overset{\textnormal{\cite[Lemma~2]{win16}}}{\le}
 2\varepsilon\log d+g(\varepsilon)
 \leq f_d(\varepsilon) \, ,
\end{align}
where the final step uses $2\le4/(1+\varepsilon)$ and $1+\varepsilon\le2$.
For a channel $\mathcal N$ and states $\ket\Psi,\ket\Phi$,
\begin{align}\label{eq:abstract-purification-distance}
 \Delta\bigl(\mathcal N(\proj\Psi),\mathcal N(\proj\Phi)\bigr)
 \overset{\textnormal{contractivity}}{\le}
 \Delta(\proj\Psi,\proj\Phi)
 \overset{\textnormal{pure-state trace distance}}{\le}
 \|\Psi-\Phi\|\, .
\end{align}

\subsection{Entanglement of formation} \label{app:abstract-formation}
Entanglement of formation is finite, convex, and nonincreasing on
average under LOCC~\cite[Sec.~II~A]{bennett_mixed-state_1996}.
Product pure-state ensembles and entropy
additivity give
\begin{align}\label{eq:abstract-formation-products}
 E_F(\rho\otimes\omega)
 \le
     E_F(\rho)+E_F(\omega) \qquad \textnormal{and} \qquad 
  E_F(\Phi_D)&=\log D \, .
\end{align}
The equality holds because every pure-state ensemble of the rank-one
state $\Phi_D$ is supported on the same vector. These facts establish
Assumptions~\ref{ass:abstract-basic}--\ref{ass:abstract-tensor}.

To see Assumption~\ref{ass:abstract-local-continuity}, let $\ket{\Psi}_{XBYZ}$ and $\ket{\Phi}_{XBYZ}$ be such that 
\begin{align}\label{eq:abstract-roof-common-marginal}
 \Psi_{YZ}=\Phi_{YZ},\qquad
 \rho:=\tr_Z\proj\Psi,\qquad
 \omega:=\tr_Z\proj\Phi,\qquad \textnormal{and} \qquad  
 \varepsilon:=\|\Psi-\Phi\|\le1\, ,
\end{align}
and evaluate entanglement across $X:BY$, with $d=\dim B$.
We may restrict $Z$ to the common support of $\Psi_Z=\Phi_Z$.
Fix $\kappa>0$ and choose a pure-state ensemble of $\rho$ whose average
entanglement is at most $E_F(\rho)+\kappa$. By the steering theorem,
it is obtained by a rank-one POVM $M_x=\proj{m_x}$ on $Z$, with
$\sum_xM_x=\id_Z$~\cite{HJW93} (see also the proof
of~\cite[Corollary~4]{win16}). Apply this same POVM to either purification,
discard $Z$, and record the outcome in a classical register $K$.
Explicitly, for $\Theta\in\{\Psi,\Phi\}$, define
\begin{align}
 \ket{v_x^\Theta}:=(\id_{XBY}\otimes\bra{m_x})\ket\Theta
 \qquad \textnormal{and} \qquad 
 \Omega^\Theta_{XBYK}:=\sum_x\proj{v_x^\Theta}\otimes\proj x_K \, .
\end{align}
The vectors $\ket{m_x}$ need not be normalized, and
$\|v_x^\Theta\|^2$ is the outcome probability. Each nonzero branch is
pure after normalization; averaging the branches gives $\rho$ or
$\omega$, respectively. Thus $H(BY|K)_{\Omega^\Theta}$ is the average
entanglement of this ensemble across $X:BY$. Moreover,
\begin{align}\label{eq:abstract-roof-common-flag}
 \Omega^\Psi_{YK}=\Omega^\Phi_{YK},
\end{align}
because the instrument acts only on $Z$ and the input $YZ$ marginals
agree. Applying~\cref{eq:abstract-purification-distance} to the same
instrument gives $\Delta(\Omega^\Psi,\Omega^\Phi)\le\varepsilon$.
The induced pure-state ensemble of $\omega$ therefore gives
\begin{align}\label{eq:abstract-formation-local}
 E_F(\omega)
 \le H(BY|K)_{\Omega^\Phi}
 \overset{\textnormal{chain rule and~\Cshref{eq:abstract-roof-common-flag}}}&{=}
       H(B|YK)_{\Omega^\Phi}+H(Y|K)_{\Omega^\Psi}\notag\\
 \overset{\textnormal{\Cshref{eq:abstract-conditional-continuity,eq:abstract-purification-distance}}}&{\le}
       H(BY|K)_{\Omega^\Psi}+2\varepsilon\log d+g(\varepsilon)\notag\\
 \overset{\textnormal{chosen ensemble}}&{\le}
       E_F(\rho)+\kappa+2\varepsilon\log d+g(\varepsilon).
\end{align}
Letting $\kappa\downarrow0$ and interchanging $\Psi$ and $\Phi$
gives the two-sided bound. Together with~\cref{eq:abstract-conditional-continuity},
this proves Assumption~\ref{ass:abstract-local-continuity}.

\subsection{Classical squashed entanglement}
\label{app:abstract-classical-squashed}
\label{app:classical-squashed}
Recall the definition of the mutual information $I(A:B)_\omega:=H(A)_\omega+H(B)_\omega-H(AB)_\omega$. For a bipartite density matrix $\rho_{AB} \in \St(AB)$, \emph{classical squashed entanglement} is defined~\cite{DHHHOW09} by
\begin{align}\label{eq:csq-definition}
 E_{\mathrm{sq},c}(\rho)
 :=\frac12\inf_{\rho=\sum_xp_x\omega_x}
                 \sum_xp_x I(A:B)_{\omega_x}.
\end{align}
Equivalently, the infimum is over extensions $\sum_xp_x\omega_x\otimes\proj x_X$ with a
classical register $X$, and the objective is $I(A:B|X)/2$.\footnote{This explains the connection to the \emph{squashed entanglement}~\cite{CW04} where the extension is quantum.}
Its regularization, defined by~\cref{eq:abstract-regularization},
is denoted by $E_{\mathrm{sq},c}^\infty$.

This mixed convex roof of $I(A:B)/2$ is finite, convex, and
nonincreasing on average under LOCC
by~\cite[Theorem~1 and Secs.~IV~D--E]{DHHHOW09}.
Product ensembles and additivity of mutual information give
\begin{align}\label{eq:abstract-classical-products}
 E_{\mathrm{sq},c}(\rho\otimes\omega)
 \overset{\textnormal{product ensembles}}{\le}
     E_{\mathrm{sq},c}(\rho)+E_{\mathrm{sq},c}(\omega) \qquad \textnormal{and} \qquad
  E_{\mathrm{sq},c}(\Phi_D)&=\log D.
\end{align}
The normalization again follows because any ensemble of a rank-one
state has every component supported on its one-dimensional support,
and $I(A:B)_{\Phi_D}/2=\log D$. This verifies
Assumptions~\ref{ass:abstract-basic}--\ref{ass:abstract-tensor}.

For Assumption~\ref{ass:abstract-local-continuity}, put $d=\dim B$ and use
the purifications in~\cref{eq:abstract-roof-common-marginal}.
Choose a mixed-state ensemble of $\rho$ with objective at most
$E_{\mathrm{sq},c}(\rho)+\kappa$.
The mixed-ensemble steering identity in the proof
of~\cite[Corollary~4]{win16} realizes it by a POVM $\{M_x\}$ on $Z$.
Apply its instrument with Kraus operators $\sqrt{M_x}$ to both
purifications, keeping both the residual quantum register $Z$ and
the classical outcome $K$
\begin{align}\label{eq:abstract-classical-instrument}
 \Omega^\Psi
 :=\sum_x(\id_{XBY}\otimes\sqrt{M_x})\proj\Psi
              (\id_{XBY}\otimes\sqrt{M_x})\otimes\proj x_K,
\end{align}
and similarly for $\Omega^\Phi$.
The conditional state on $XBYZ$ is pure in each branch, and
\begin{align}\label{eq:abstract-classical-common-flag}
 \Omega^\Psi_{YZK}
 =
 \Omega^\Phi_{YZK} \, ,
\end{align}
because $\Psi_{YZ}=\Phi_{YZ}$.
To isolate the terms that can vary, use purity in each branch to write
$H(X|K)=H(BYZ|K)$ and $H(XBY|K)=H(Z|K)$. The chain rule then gives
\begin{align}\label{eq:abstract-classical-local-objective}
 \frac12 I(X:BY|K)_\Omega
\!=\! \frac12\bigl(H(B|YK)_\Omega+H(B|YZK)_\Omega\bigr) \!+\!\frac12\bigl(H(Y|K)_\Omega+H(YZ|K)_\Omega-H(Z|K)_\Omega\bigr).
\end{align}
The final bracket cancels between $\Omega^\Psi$ and
$\Omega^\Phi$ by~\cref{eq:abstract-classical-common-flag}.
The channel in~\cref{eq:abstract-classical-instrument} gives
$\Delta(\Omega^\Psi,\Omega^\Phi)\le\varepsilon$
by~\cref{eq:abstract-purification-distance}.
Applying continuity bounds yields
\begin{align}\label{eq:abstract-classical-local}
 E_{\mathrm{sq},c}(\omega)
\le \frac12I(X:BY|K)_{\Omega^\Phi}
 \overset{\textnormal{continuity}}&{\le}
       \frac12I(X:BY|K)_{\Omega^\Psi}
                         +2\varepsilon\log d+g(\varepsilon)\notag\\
 \overset{\textnormal{chosen ensemble}}&{\le}
       E_{\mathrm{sq},c}(\rho)+\kappa+2\varepsilon\log d+g(\varepsilon).
\end{align}
Let $\kappa\downarrow0$ and interchange the purifications.
By~\cref{eq:abstract-conditional-continuity}, this proves
Assumption~\ref{ass:abstract-local-continuity}.

\subsection{Relative entropy of entanglement}\label{app:general-er}
For a bipartite state $\rho$, the relative entropy of entanglement is
\begin{equation}\label{eq:general-er-definition}
 E_R(\rho):=\inf_{\sigma\in\operatorname{SEP}}D(\rho\Vert\sigma) \, ,
\end{equation}
where $\operatorname{SEP}$ is the set of states separable across the specified bipartition.
The relative entropy is $D(\rho\Vert\sigma)=\tr[\rho(\log\rho-\log\sigma)]$ when
$\supp\rho\subseteq\supp\sigma$ and $+\infty$ otherwise.
Nonnegativity, finiteness, convexity, LOCC
monotonicity, tensor subadditivity, and $E_R(\Phi_D)=\log D$ are standard
properties~\cite{vedral_plenio_1998,PS07}, verifying
Assumptions~\ref{ass:abstract-basic}--\ref{ass:abstract-tensor}.

We next show that Assumption~\ref{ass:abstract-local-continuity} is satisfied.
For $\rho \in \St(XBY)$ with bipartition $X:BY$, write
$\rho^{\leftarrow}$ for the same density matrix with bipartition
$XB:Y$, and put
\begin{equation}\label{eq:general-er-relocation}
 G(\rho):=E_R(\rho)-E_R(\rho^{\leftarrow}).
\end{equation}
Teleporting $B$ in either direction uses a maximally entangled state of
Schmidt rank $d=\dim B$~\cite{bennett_teleportation_1993}. Consequently,
\begin{align}\label{eq:general-er-relocation-bound}
 E_R(\rho)
 &\overset{\textnormal{teleportation is LOCC}}{\le} \!
 E_R(\rho^{\leftarrow}\otimes\Phi_d)
 \!\overset{\textnormal{subadditivity}}{\le}\!
 E_R(\rho^{\leftarrow})+\log d
 \qquad \textnormal{and} \qquad  |G(\rho)|\le\log d\, ,
\end{align}
where the last inequality also uses teleportation in the opposite
direction.

The relative entropy of entanglement satisfies the known mixture
bound~\cite[Eq.~(9)]{HHHO05}
\begin{equation}\label{eq:general-er-mixture}
 0\le (1-p)E_R(\rho)+pE_R(\omega)
       -E_R((1-p)\rho+p\omega)\le h(p)\, .
\end{equation}
The lower bound is convexity. The two mixing errors for the
bipartitions in~\cref{eq:general-er-relocation} both lie in $[0,h(p)]$.
Their difference therefore has absolute value at most $h(p)$, giving
\begin{equation}\label{eq:general-er-affinity}
 |G((1-p)\rho+p\omega)-(1-p)G(\rho)-pG(\omega)|\le h(p).
\end{equation}
We may therefore apply the continuity theorem for bounded functions
with this mixture property~\cite[Proposition~VI.1]{mosonyi_hiai_2011}.
With $f_d$ as defined in~\cref{eq:abstract-local-continuity}, this gives
\begin{equation}\label{eq:general-er-defect-continuity}
 |G(\rho)-G(\omega)|
 \overset{\textnormal{\Cshref{eq:general-er-relocation-bound,eq:general-er-affinity}}}{\le}
 f_d\bigl(\Delta(\rho,\omega)\bigr).
\end{equation}

Now let $\ket\Psi,\ket\Phi$ be the purifications in Assumption~\ref{ass:abstract-local-continuity}, and put
$\rho=\tr_Z\proj\Psi$ and $\omega=\tr_Z\proj\Phi$.
Their $YZ$ marginals agree, so purification uniqueness gives a unitary
on $XB$ carrying $\ket\Psi$ to $\ket\Phi$. This unitary is local for
the bipartition $XB:Y$, and hence
\begin{align}\label{eq:general-er-local-comparison}
 E_R(\rho^{\leftarrow})
 &\overset{\textnormal{local unitary invariance}}{=}
 E_R(\omega^{\leftarrow})
 \qquad \textnormal{and} \qquad
 \Delta(\rho,\omega)
 \overset{\textnormal{contractivity}}{\le}
 \norm{\ket\Psi-\ket\Phi}\le\varepsilon.
\end{align}
By~\cref{eq:general-er-local-comparison}, the relocated entanglement terms
cancel in $G(\rho)-G(\omega)$ and $\Delta(\rho,\omega)\le\varepsilon$.
Since $f_d$ is nondecreasing on $[0,1]$,
\cref{eq:general-er-defect-continuity} gives
\begin{equation}\label{eq:general-er-modulus}
 |E_R(\rho)-E_R(\omega)|
 =|G(\rho)-G(\omega)|
 \le f_d \bigl(\Delta(\rho,\omega)\bigr)
 \le f_d(\varepsilon).
\end{equation}
This proves Assumption~\ref{ass:abstract-local-continuity}.

\bibliographystyle{arxiv_no_month}
\bibliography{bibliofile}

\end{document}